%% file: main.tex
\documentclass[a4paper,preprint,5p,twocolumn,authoryear]{elsarticle}

\usepackage{graphicx}
\usepackage{amsmath}
\usepackage{txfonts}
\usepackage{xcolor}
\usepackage[colorlinks=true, citecolor=blue, linkcolor=blue, urlcolor=blue]{hyperref}

\defcitealias{dinesh2026}{D26}

\newcommand{\ion}[2]{#1\,{\textsc{#2}}}
\newcommand{\tablefoot}[1]{\par\smallskip{\footnotesize #1}}

\journal{Journal of High Energy Astrophysics}

\begin{document}

\begin{frontmatter}

\title{Gamma-ray period stability and pulsar timing array limits on
       supermassive binary black hole candidates in blazars}

\author[ucm]{Alberto Dom\'inguez\corref{cor1}}
\ead{alberto.d@ucm.es}
\author[ucm]{Adithiya Dinesh}
\author[ift]{Juan Garc\'ia-Bellido}

\cortext[cor1]{Corresponding author}

\affiliation[ucm]{organization={IPARCOS and Department of EMFTEL, Universidad Complutense de Madrid},
            city={Madrid},
            postcode={E-28040},
            country={Spain}}
\affiliation[ift]{organization={Instituto de Física Teórica UAM-CSIC, Universidad Autónoma de Madrid},
            addressline={Cantoblanco},
            city={Madrid},
            postcode={E-28049},
            country={Spain}}

\begin{abstract}
Supermassive binary black holes (SMBBHs) are the leading candidate sources of
the nanohertz gravitational-wave (GW) background reported by pulsar timing
arrays (PTAs), but no individual continuous-wave (CW) source has been
identified. A morphological analysis of 18.1\,yr of \textit{Fermi}-LAT blazar
light curves has separated year-scale quasi-periodic oscillations with stable
and evolving periods.
We convert the period stability into limits on putative binaries, compare
them with PTA limits, and test whether the measured drifts can be GW-driven.
Assuming that the gamma-ray period is the orbital period of a circular,
GW-driven binary, we map the fractional drift rate onto a maximum CW strain
that scales with the drift rate divided by the distance and the square of the
frequency, independent of the chirp mass at leading order. We apply this relation to
nine blazars: eight with stable periods, six of which have periods long
enough that the 18.1\,yr light curves contain fewer than three cycles, and
Mkn~501 as a special case. We also test whether the measured
drifts can be GW-driven, in these nine blazars and in six with evolving periods. All comparisons use the
public NANOGrav 15\,yr limits at each sky position and frequency.
For four distant sources, all
with fewer than three observed cycles, the gamma-ray bound is tighter than the
PTA limit (strain ratios $0.24-0.68$); for the other five, including Mkn~501, the PTA limit is. No target is testable at its catalog black hole mass. Mkn~501 comes
closest, but the scatter of the $M_{\rm BH}$--$\sigma_*$ relation spreads its
strain ratio over $0.094-1.1$. The PTA non-detection excludes GW-driven decay at
the measured rate in PKS~0537$-$441 and B2~1215+30. The GW background excludes no individual source.
If their gamma-ray periods are orbital, which the data do not establish, these
blazars are candidates for targeted CW searches with sky position and frequency
fixed electromagnetically. For stable periods the gamma-ray data already compete
with public PTA limits; for evolving periods, PTA data discriminate between
orbital decay and other drivers.
\end{abstract}

\begin{keyword}
Blazars \sep Supermassive black hole binaries \sep Gravitational waves \sep
Pulsar timing arrays \sep Quasi-periodic oscillations \sep Gamma-ray astronomy
\end{keyword}

\end{frontmatter}

\section{Introduction}
\label{sec:intro}

Supermassive binary black holes (SMBBHs) form as a natural consequence of
hierarchical galaxy mergers and are the primary candidate sources of the
nanohertz gravitational-wave (GW) background
\citep[e.g.][]{begelman1980,sesana2013,burkespolaor2019}. Pulsar timing array (PTA)
experiments have now reported evidence for such a background, with
Hellings--Downs angular correlations detected at varying significance across
independent data sets \citep{agazie2023gwb,antoniadis2023,reardon2023}. The
outstanding challenge is the identification of the individual, continuous-wave
(CW) sources that build the background up. PTA data have already been used to test individual SMBBH candidates
\citep{arzoumanian2020,cardinaltremblay2026}, the binary interpretation of
periodic quasars \citep{sesana2018} and the blazar population as a whole
\citep{holgado2018}, and the strains of candidates traced by periodic light
curves have been forecast source by source \citep{xin2021}. Locating the electromagnetic (EM) counterpart of
even one such system would break parameter degeneracies that GW data alone
cannot, yielding joint constraints on binary masses, orbital parameters and
merger timescales \citep[e.g.][]{sesana2013,charisi2022,charisi2025}.

Blazars, active galactic nuclei (AGN) whose relativistic jets are oriented
close to the line of sight \citep{urry1995}, are attractive targets for this
search. Year-scale quasi-periodic oscillations (QPOs) in their gamma-ray light
curves have long been proposed as signatures of orbital motion in SMBBH systems
\citep[e.g.][]{valtonen2008,dotti2012}. The best-studied case, PG~1553+113, shows a
$\sim2.2$\,yr modulation across the radio, optical, X-ray and gamma-ray bands
\citep{abdollahi2024},
and explicit binary models have been proposed for this source, both from the
structure of its gamma-ray peaks \citep{tavani2018} and from the tentative
detection of a second, $\sim22$\,yr period in its century-long optical record
\citep{adhikari2024}; the X-ray behavior has since been tested directly
with targeted monitoring \citep{penil2026xray}. The difficulty is that blazar variability is
dominated by stochastic red noise \citep[e.g.][]{abdo2010,vaughan2016}, which readily
generates transient features that mimic periodicity
\citep[e.g.][]{vaughan2003,ackermann2015,sandrinelli2016}. Classifying a light curve as
merely ``periodic'' or ``stochastic'' is therefore insufficient to identify the
physical driver of the modulation \citep{dinesh2026}. The point is underlined
by recent reanalyses: extending the baseline beyond 17\,yr, and accounting for
the distortions introduced by observational gaps, leaves only a small minority
of previously reported candidates standing, with global significances consistent
with zero once the trial factor is applied
\citep{penil2025gaps,penil2026revisit}.

\citet{dinesh2026}, hereafter \citetalias{dinesh2026}, addressed this
ambiguity with a morphology-based framework applied to 18.1\,yr of observations
with the Large Area Telescope (LAT) on board \textit{Fermi}. Singular Spectrum
Analysis \citep[applied to \textit{Fermi}-LAT blazars by][]{rico2025}
selects the oscillatory mode and its period, and Weighted Wavelet Z-transform
(WWZ) ridge tracking on the light curve then measures four diagnostic
parameters, namely cycle-weighted coherence $Q$, fractional drift rate
$\varepsilon$, period volatility $\sigma_{\ln P}$ and persistence $\Pi$. The
most restrictive tier, Rank~I, requires coherence ($Q>3$), at least three
observed cycles, near-complete persistence ($\Pi>0.90$, where $\Pi$ is the
persistence corrected for the wavelet cone of influence, COI), negligible secular
drift ($|\varepsilon|<0.02\,{\rm yr}^{-1}$) and low volatility
($\sigma_{\ln P}<0.06$), all evaluated at their $1\sigma$ worst-case bounds.
Rank~II collects coherent, long-lived modulations whose drift or volatility
fails that stationarity test. \citetalias{dinesh2026} propose the Rank~I
sources as candidates for continued monitoring and CW searches, while noting
that their stability does not establish a binary origin. They identify the
Rank~II sources whose drift is resolved as natural targets for tests of
precession, and six coherent, longer-period Rank~III sources as requiring a
longer baseline to test their stability. The ranks are a selection framework,
not a detection significance, and we treat them as such throughout.

\citetalias{dinesh2026} already note that their period-stability limits fall
short of what is needed to detect orbital decay, and that their Rank~I sources
are useful to PTA searches mainly as priors. The present paper adds four things
to that statement. First, the closed-form, chirp-mass-free strain ceiling of
Eq.~(\ref{eq:h0max}), which converts a drift bound directly into the quantity a
CW search must beat and requires no mass estimate. Second, a source-by-source
comparison against sky- and frequency-resolved PTA limits, in place of a
band-level statement. Third, the converse use of the same relation for sources
whose drift is measured: the strain that GW-driven decay at the measured rate
would produce, which a PTA non-detection can exclude. Fourth, a forecast of
the drift precision required for the EM channel to
become informative about astrophysical masses, and the baseline needed to reach
that precision.

Because orbital decay of a compact SMBBH is driven by GW emission, an
observational ceiling on the secular drift translates directly into a ceiling
on the chirp mass \citep{peters1964}, and thence into a ceiling on the CW strain
the system can produce at Earth. Comparing that ceiling with the localized
sensitivity of current PTA data sets places the two constraints side by side.
Neither channel turns out to be uniformly the tighter: the drift bound already
outperforms the PTA limit for the most stable distant sources, the PTA limit is
tighter for the nearby ones, and for no source does either yet reach the strain
expected from its measured central mass. We quantify how far each source is
from that point.

Section~\ref{sec:theory} sets out the mapping between morphological parameters
and CW observables, Sect.~\ref{sec:sample} defines the samples,
Sect.~\ref{sec:methodology} the drift ceilings and the PTA cross-match,
Sect.~\ref{sec:results} presents the results, Sect.~\ref{sec:caveats} discusses
systematics, and Sect.~\ref{sec:conclusions} summarizes our conclusions. Throughout we adopt a
flat $\Lambda$CDM cosmology with $H_0=70\,{\rm km\,s^{-1}\,Mpc^{-1}}$ and
$\Omega_m=0.3$.

\section{From QPO morphology to CW observables}
\label{sec:theory}

We work throughout under the rigid-driver hypothesis of \citetalias{dinesh2026} (Scenario~A):
the observed QPO is the direct kinematic imprint of the Keplerian orbit of a
circularized SMBBH. Section~\ref{sec:caveats} examines what happens when this
assumption is relaxed.

\subsection{Frames and the GW frequency}
\label{sec:frames}

All quantities extracted by the \citetalias{dinesh2026} pipeline are measured in the observer
frame: $P_{\rm obs}$ is the period of the modulation as observed in the
\textit{Fermi}-LAT light curve, and $\varepsilon$ is its fractional change per
unit observer time. Keeping this frame consistent is essential, because
period and time dilate by the same factor: with
$P_{\rm obs}=(1+z)P_{\rm rest}$ and ${\rm d}t_{\rm obs}=(1+z){\rm d}t_{\rm rest}$,

\begin{equation}
\varepsilon_{\rm obs}\equiv\frac{1}{P_{\rm obs}}\frac{{\rm d}P_{\rm obs}}
{{\rm d}t_{\rm obs}}=\frac{\varepsilon_{\rm rest}}{1+z} .
\label{eq:eps_frame}
\end{equation}

For a circular binary the dominant quadrupole radiation is emitted at twice the
orbital frequency, and the GW frequency as received at Earth is

\begin{equation}
f_{\rm obs}=\frac{2}{P_{\rm obs}} ,
\label{eq:fgw}
\end{equation}
with no explicit redshift factor: the $(1+z)$ that converts the rest-frame
orbital period into the observed one is already contained in $P_{\rm obs}$.
Combining an observer-frame $\varepsilon$ with a rest-frame frequency
$2(1+z)/P_{\rm obs}$, as is easy to do inadvertently, biases the inferred chirp
mass by $(1+z)^{-1}$ and the strain by $(1+z)^{-1}$; for the highest-redshift
members of our sample this is a factor of two.

\subsection{Drift as a chirp-mass diagnostic}
\label{sec:drift}

At leading post-Newtonian (PN) order, 0-PN, the frequency evolution of a circular binary is set
entirely by the redshifted chirp mass
$\mathcal{M}_z\equiv(1+z)\mathcal{M}$, where
$\mathcal{M}=(m_1m_2)^{3/5}/(m_1+m_2)^{1/5}$:

\begin{equation}
\dot f_{\rm obs}=\frac{96}{5}\,\pi^{8/3}
\left(\frac{G\mathcal{M}_z}{c^{3}}\right)^{5/3}f_{\rm obs}^{11/3} .
\label{eq:fdot}
\end{equation}

Since $f\propto P^{-1}$, the fractional frequency drift equals the fractional
period drift in magnitude, $\dot f_{\rm obs}/f_{\rm obs}=-\dot P_{\rm obs}/
P_{\rm obs}=|\varepsilon_{\rm obs}|$, and dividing Eq.~(\ref{eq:fdot}) by
$f_{\rm obs}$ gives

\begin{equation}
|\varepsilon_{\rm obs}|=\frac{96}{5}\,\pi^{8/3}
\left(\frac{G\mathcal{M}_z}{c^{3}}\right)^{5/3}f_{\rm obs}^{8/3} .
\label{eq:eps_of_M}
\end{equation}

Equations~(\ref{eq:eps_frame})--(\ref{eq:eps_of_M}) are mutually consistent:
Eq.~(\ref{eq:eps_of_M}) is the rest-frame relation with every quantity
redshifted, and returns the intrinsic chirp mass through
$\mathcal{M}=\mathcal{M}_z/(1+z)$. Inverting Eq.~(\ref{eq:eps_of_M}), an observational ceiling
$\varepsilon_{\max}$ on the drift implies a ceiling on the mass,

\begin{equation}
\mathcal{M}_{z,\max}=\frac{c^{3}}{G}
\left(\frac{5\,|\varepsilon_{\max}|}
{96\,\pi^{8/3}f_{\rm obs}^{8/3}}\right)^{3/5} .
\label{eq:Mmax}
\end{equation}

A binary heavier than this would radiate strongly enough to drive a secular
period drift larger than the observed bound. Because
$f_{\rm obs}\propto P_{\rm obs}^{-1}$, the ceiling scales as
$\mathcal{M}_{z,\max}\propto\varepsilon_{\max}^{3/5}\,P_{\rm obs}^{8/5}$, a mild
dependence on the period that enters the error budget of Sect.~\ref{sec:driftceiling}.

\subsection{The strain ceiling}
\label{sec:strain}

We adopt the amplitude convention used by PTA collaborations
\citep[][their Eq.~7]{agazie2023cw},

\begin{equation}
h_{0}=\frac{2}{d_L}\left(\frac{G\mathcal{M}_z}{c^{2}}\right)^{5/3}
\left(\frac{\pi f_{\rm obs}}{c}\right)^{2/3} ,
\label{eq:h0}
\end{equation}
in which the two polarizations have amplitudes $h_0(1+\cos^2\iota)/2$ and
$h_0\cos\iota$. The alternative ``optimal'' normalization with a leading factor
of 4 is exactly $2h_0$ and must not be compared directly against published PTA
upper limits, since that comparison overstates the constraint ratio by a factor
of two.

Substituting Eq.~(\ref{eq:Mmax}) into Eq.~(\ref{eq:h0}) causes the chirp mass
to cancel identically, leaving a closed form that is exact at this leading
(0-PN) order (derived in \ref{app:closed}):

\begin{equation}
h_{0,\max}=\frac{5}{48\pi^{2}}\,
\frac{c\,|\varepsilon_{\max}|}{d_L\,f_{\rm obs}^{2}}
\label{eq:h0max}
\end{equation}

This is the central relation of the paper. We call $h_{0,\max}$ the EM strain
ceiling, to distinguish the quantity from the PTA strain limit $h_{0,\rm PTA}$ of
Sect.~\ref{sec:crossmatch}; both are upper limits on $h_0$. The maximum CW strain
compatible with an observed drift limit depends only on three measured quantities (the
drift ceiling, the luminosity distance and the observed period) and is
independent of any assumption about the individual black hole masses. The ceiling scales
as $h_{0,\max}\propto\varepsilon_{\max}P_{\rm obs}^{2}/d_L$: nearby,
long-period, weakly constrained systems have the largest ceilings.

\paragraph{Inclination.}
Blazar jets lie close to the line of sight, and a binary whose orbital angular
momentum is aligned with the jet is viewed nearly face-on. Applying an
inclination-marginalized PTA limit to such a source is conservative, by a factor
of $1.58$ in strain (\ref{app:pta}).

\subsection{Time to coalescence}
\label{sec:tmerge}

For a GW-driven circular inspiral the time remaining to coalescence follows
from $f/\dot f=(8/3)\,t_{\rm merge}$, which gives

\begin{equation}
t_{\rm merge}=\frac{3}{8}\left|\frac{P}{\dot P}\right|
=\frac{3}{8\,|\varepsilon|} .
\label{eq:tmerge}
\end{equation}

Within the same circular, GW-driven model a drift ceiling therefore yields an
exact lower bound on
$t_{\rm merge}$ that is independent of the period, the distance and the masses.
The minimum merger time $t_{\rm merge,min}$ is therefore the one quantity in this analysis that can be evaluated without
any ancillary information. Equation~(\ref{eq:tmerge}) is an
observer-frame timescale; the corresponding rest-frame value is
$t_{\rm merge}/(1+z)$.

\subsection{Mass ratio}
\label{sec:massratio}

Writing $m_1=M_{\rm tot}/(1+q)$ and $m_2=qM_{\rm tot}/(1+q)$ with
$q\equiv m_2/m_1\le1$, the chirp mass is

\begin{equation}
\mathcal{M}=M_{\rm tot}\,\frac{q^{3/5}}{(1+q)^{6/5}}
=M_{\rm tot}\,\eta^{3/5},\qquad \eta=\frac{q}{(1+q)^{2}} ,
\label{eq:massratio}
\end{equation}
where $\eta$ is the symmetric mass ratio. For an equal-mass binary Eq.~(\ref{eq:massratio}) gives
$\mathcal{M}=M_{\rm tot}/2^{6/5}=0.435\,M_{\rm tot}$. We note that the exponent
in the denominator is $6/5$, not $1/5$; the latter overestimates
$\mathcal{M}$ by a factor of two at $q=1$ and correspondingly distorts any
inferred mass-ratio bound. Given an independent estimate of $M_{\rm tot}$ and a
ceiling $\mathcal{M}_{\max}$, Eq.~(\ref{eq:massratio}) is inverted numerically
for $q_{\max}$; the constraint is vacuous whenever
$\mathcal{M}_{\max}\ge0.435\,M_{\rm tot}$.

\section{Sample}
\label{sec:sample}

\subsection{Selection}
\label{sec:selection}

Our targets are drawn from the classification of \citetalias{dinesh2026},
based on \textit{Fermi}-LAT monitoring of the blazar population of the fourth \textit{Fermi}-LAT source catalog (4FGL)
\citep{atwood2009,abdollahi2020,abdollahi2023}. Of 120 light curves analyzed,
97 pass an uncertainty-quality selection. Rank~I membership then requires, at
the one-sided worst-case bound from flux randomization,
\begin{enumerate}
  \item coherence, $Q-\Delta Q>3$;
  \item at least three observed cycles, $N_{\rm active}>3$;
  \item stationarity, $|\varepsilon|+\Delta\varepsilon<0.02\,{\rm yr}^{-1}$, and
        low volatility, $\sigma_{\ln P}+\Delta\sigma_{\ln P}<0.06$;
  \item near-complete persistence, $\Pi-\Delta\Pi>0.90$, where $\Pi$ is
        corrected for the COI.
\end{enumerate}
Two sources qualify, PG~1553+113 and B2~1215+30. \citetalias{dinesh2026}
calibrate the tier against
$10\,000$ red-noise light curves processed identically. Red noise reaches
Rank~I at $1.1\%$ per light curve, which implies that about one of the two
Rank~I sources is a red-noise interloper; PG~1553+113 has a false-alarm
probability of $4.7\%$ after trials, and B2~1215+30 is consistent with red noise.
Source classes throughout are those adopted by \citetalias{dinesh2026}.

One feature of that selection bears directly on what follows. The COI blanks a
band of width $\lambda P$ at each end of the light curve, with
$\lambda=1/(2\pi\sqrt{c_{\rm M}})\simeq1.42$ for the adopted Morlet decay
parameter $c_{\rm M}$, which is distinct from the speed of light $c$. The
observable cycle count is therefore $\Pi\,(N_{\max}-2\lambda)$, not
$N_{\max}=T_{\rm obs}/P$, and a three-cycle criterion can be met only below
\begin{equation}
P_{\rm ceil}=\frac{T_{\rm obs}}{3+2\lambda}=\frac{18.1\,{\rm yr}}{5.85}
\simeq3.09\,{\rm yr} .
\label{eq:pceil}
\end{equation}
A modulation at a longer period cannot be followed for three cycles at any
amplitude. \citetalias{dinesh2026} collect the coherent candidates that fail
Rank~I on this criterion in a subclass III$_P$ of their Rank~III, and state that they
fall short of Rank~I because of the length of the baseline, not because of their
variability.

\subsection{The primary sample}
\label{sec:primary}

For the present analysis the cycle-count criterion selects against precisely the sources
that are most informative. The strain ceiling scales as
$h_{0,\max}\propto P_{\rm obs}^{2}$ (Eq.~\ref{eq:h0max}), and the GW frequency
$f_{\rm obs}=2/P_{\rm obs}$ falls with period toward the band where PTAs are
most sensitive. A cut at $P<3.09$\,yr removes the long-period, low-frequency end
of the distribution, and applied strictly the cut would leave a single source.

We therefore define the primary sample as the two Rank~I sources together with the six
III$_P$ sources of \citetalias{dinesh2026}: ZS~0214+083, PKS~0426$-$380,
PKS~0454$-$234, S5~1044+71, S4~1144+40 and TXS~1902+556. Using the values
tabulated by \citetalias{dinesh2026} and the same worst-case bounds, we verified
that each of the six passes every other Rank~I criterion:
$Q-\Delta Q=3.1-4.5$, $|\varepsilon|+\Delta\varepsilon\le0.012\,{\rm yr}^{-1}$,
$\sigma_{\ln P}+\Delta\sigma_{\ln P}\le0.044$ and $\Pi-\Delta\Pi\ge0.93$. Their
cycle counts, $N_{\rm active}=2.2-2.9$, sit at the attainable maximum. At
$T_{\rm obs}=25$\,yr the ceiling moves to $4.3$\,yr, and
\citetalias{dinesh2026} note that all six would then become eligible for the
rigidity test without any change to the pipeline. S5~1044+71 deserves mention:
its period is as stable as any in the parent sample, and the source is one of the two
sources above $3\sigma$ in the independent reanalysis of
\citet{penil2026revisit}. A multiwavelength study confirms the $\sim3$\,yr periodicity of S5~1044+71 and interprets the modulation as a precessing jet \citep{cerruti2027}, a reading
that the stability measured by \citetalias{dinesh2026} does not exclude and
that would place its GW frequency outside the band considered here
(Sect.~\ref{sec:mapping}).

One caveat applies to the III$_P$ sources and should be kept in view. A
modulation followed for $2.2-2.9$ cycles is more weakly constrained in period
than one followed for more than three. \citetalias{dinesh2026} do not quote a
red-noise rate for this subclass, but their controls provide one. All 30
controls that reach III$_P$ belong to their unbiased calibration subset of 853,
which was flux-randomized irrespective of rank. Of these, 17 also pass the
coherence and persistence tests at their worst-case bounds and the drift and
volatility tests at their central values, a selection looser than ours. The
resulting rate, $2.0\%$ per light curve (95\% range $1.2-3.2\%$), predicts
$2.4$ such sources among the 120 light curves, against the six observed
($p\simeq0.04$). The subclass is therefore in modest excess over red noise,
and about two of its six members are expected to be interlopers. III$_P$ sources are marked with an asterisk in the tables and with squares in the figures. The expected interlopers matter for one result in particular: every source for which the drift bound proves tighter than the
PTA limit (Sect.~\ref{sec:results_joint}) is a III$_P$ member, and that result
is conditional on drift measurements made over fewer than three cycles.

\subsection{Mkn~501 as a special case}
\label{sec:mkn501}

Mkn~501 ($z=0.0336$) is a member of the III$_Q$ subclass of
\citetalias{dinesh2026}: its coherence, $Q=2.3\pm0.2$, fails the coherence criterion
$Q-\Delta Q>3$. The source would also fail the cycle-count criterion, since at
$P_{\rm obs}=4.01$\,yr the COI-free baseline contains $N_{\rm active}=1.70$
cycles. The other parameters of Mkn~501 are those of a stable periodicity: the modulation is
present over the whole observable baseline ($\Pi=1.02\pm0.07$), the drift is
consistent with zero ($|\varepsilon|=0.0027\pm0.0043\,{\rm yr}^{-1}$) and the
volatility is low ($\sigma_{\ln P}=0.0052\pm0.0017$). The coherence is low
partly for the same reason as the cycle count. $Q$ integrates the amplitude
signal-to-noise ratio along the ridge, and if $Q$ scales linearly with the
number of cycles followed, as for a ridge of constant signal-to-noise ratio,
three cycles at the same mean signal-to-noise ratio would give $Q\simeq4$.

We carry Mkn~501 explicitly, for three reasons that bear on this analysis and
not on the light-curve morphology. Mkn~501 is the nearest target
($d_L=148$\,Mpc), which maximizes both the strain ceiling and the expected
strain at fixed mass. The host galaxy of Mkn~501 has dedicated stellar velocity dispersion
measurements, which make Mkn~501 one of very few targets for which the PTA comparison
can be posed in terms of a measured mass. And Mkn~501 has three decades of
imaging atmospheric Cherenkov telescope coverage
\citep[e.g.][]{quinn1996,albert2007mkn501}, which makes the gamma-ray modulation directly accessible
to multiwavelength tests. Mkn~501 fails two of the Rank~I selection criteria and is therefore
not part of the primary sample. In the tables, Mkn~501 carries the symbol
$\ddagger$ and appears in a separate row below the primary sample; in
Fig.~\ref{fig:plane}, Mkn~501 is the gray star. No statement about the primary
sample includes Mkn~501.

\subsection{Rank~II: a test instead of a ceiling}
\label{sec:rank2sample}

The six Rank~II sources of \citetalias{dinesh2026} (TXS~0141+268, 3C~66A,
PKS~1509+022, PKS~0537$-$441, PKS~1502+106 and Mkn~421) show coherent,
long-lived modulation that fails the rigidity test: in all six the worst-case
drift bound exceeds the stationarity threshold, and four also have intermediate
volatility. The drift itself is resolved, with $|\varepsilon|>2\Delta\varepsilon$,
in three of them, TXS~0141+268, PKS~0537$-$441 and PKS~1502+106, whose drifts
correspond to period-change timescales of decades, too fast for GW-driven decay
according to \citetalias{dinesh2026}. Five of the six lengthen. A drift ceiling is not the right construction for these sources.
We instead ask, source by source, whether GW-driven decay at the measured rate
would produce a strain that the PTA should already have detected
(Sect.~\ref{sec:results_rank2}). The test uses Eq.~(\ref{eq:h0max}) with the
measured drift in place of a bound and requires no mass estimate.
\citetalias{dinesh2026} expect about half of the six to be red-noise
interlopers, since a red-noise ridge that shifts its dominant period is measured
as a drift, and the test is conditional on the drift being real.

The remaining Rank~III subclasses are not used. Their members fail on
coherence (III$_Q$, apart from Mkn~501), on volatility consistent with red noise
(III$_\sigma$) or on persistence (III$_\Pi$), and none of these failures leaves
a measured period whose stability can be mapped onto an orbit.

\subsection{Distances}
\label{sec:distances}

Converting morphology into physical GW constraints requires the redshift, both
to obtain the luminosity distance in Eq.~(\ref{eq:h0max}) and to convert
$\mathcal{M}_z$ into an intrinsic mass. Redshifts are taken from the
compilation of \citetalias{dinesh2026}, which builds on the First Cosmic Gamma-ray Horizon (1CGH) catalog
\citep{arsioli2025}; one source requires comment.

PG~1553+113 has no spectroscopic redshift: the historical value $z=0.360$ traces
to a spectral feature identified as Ly$\alpha$ by \citet{millergreen1983} but
subsequently shown to be spurious \citep{falomotreves1990}. Modern constraints
are tight and mutually consistent: intervening Ly$\alpha$ absorbers give
$z>0.395$, with $z\lesssim0.58$ from the absence of Ly$\beta$ systems
\citep{danforth2010}; a galaxy-group association places the source at $z=0.433$
\citep{torreszafra2018,johnson2019}; and an independent Ly$\alpha$-forest
analysis returns the same value \citep{dorigojones2022}. We adopt $z=0.433$, in
agreement with \citetalias{dinesh2026}. The residual range permitted by these
constraints, $0.395<z<0.58$, propagates to $h_{0,\max}$ through $d_L^{-1}$ as
$+11\%$ and $-30\%$ respectively. Neither extreme displaces PG~1553+113 from the
PTA-limited group ($\mathcal{R}=3.4$ and $2.1$ at the two extremes).

B2~1215+30 lies at $z=0.131$, from [\ion{O}{ii}] and [\ion{O}{iii}] emission
\citep{paiano2017}, consistent with Ly$\alpha$ emission at $z=0.1305$
\citep{furniss2019} and as adopted in \citetalias{dinesh2026}. Every other
primary-sample source has a spectroscopic redshift except TXS~1902+556, for
which the compilation of \citetalias{dinesh2026} gives $0.727<z<0.83$. The lower
limit comes from an intervening \ion{Mg}{ii} absorber, and the upper limit from
the attenuation of the high-energy spectrum by the extragalactic background
light (EBL). Because $h_{0,\max}\propto d_L^{-1}$, the lower limit gives the
largest ceiling compatible with the data, and the values quoted for this source
are upper bounds. Among the Rank~II sources, TXS~0141+268 has only an upper
limit, $z<2.38$. For the exclusion test of Sect.~\ref{sec:results_rank2} the
conservative choice is the largest distance, which gives the smallest strain.
EBL-based limits \citep{dominguez2011,dominguez2024z}, computed here with the
model of \citet{saldanalopez2021}, remain considerably weaker than a
spectroscopic redshift.

Sky positions are decoded directly from the 4FGL designation, whose naming
convention encodes the J2000 coordinates to a precision far finer than the
angular scale over which PTA sensitivity varies. These positions are what a
targeted CW search requires as input.

\section{Methodology}
\label{sec:methodology}

\subsection{Drift ceilings}
\label{sec:driftceiling}

The mapping of Sect.~\ref{sec:drift} requires an upper bound
$\varepsilon_{\max}$ on the observer-frame drift. \citetalias{dinesh2026}
provide the measured $|\varepsilon|$ together with the worst-case half-width
$\Delta\varepsilon$ of its flux-randomization interval for every source, and we
adopt the $2\sigma$ bound
\begin{equation}
\varepsilon_{\max}=A\,\left(|\varepsilon|+2\Delta\varepsilon\right),
\qquad A=1.22 .
\label{eq:epsmax}
\end{equation}
The factor $A$ corrects for the measured response of the drift measurement.
\citetalias{dinesh2026} find by injection and recovery that a linear drift
measured on the light-curve ridge is recovered at $1/1.22$ of its injected value
in the median, nearly independently of period and amplitude, and they apply the
same factor to their own period-stability limits. An upper limit should rest on
the conservative end of a known bias, and we adopt the corrected bound as
primary; the uncorrected, recovered-space set is retained in
Table~\ref{tab:inputs} as a lower envelope.

For most of these sources $\varepsilon$ is not a measured drift, and we use
the term in that sense throughout. Across the primary sample
$|\varepsilon|/\Delta\varepsilon=0.8-5.6$. The drift is resolved at more than
$2\sigma$ only in three sources, all with the negative sign that GW-driven decay
requires: B2~1215+30 ($5.6\sigma$), PKS~0454$-$234 ($3.8\sigma$) and
PG~1553+113 ($2.7\sigma$). If the drifts of PG~1553+113 and PKS~0454$-$234 were
GW-driven, the lower ends of their $2\sigma$ intervals would imply strains of
$0.37$ and $0.14$ times the PTA limit, beyond the reach of the PTA data. The
drift of B2~1215+30, $\varepsilon=-0.0158\pm0.0028\,{\rm yr}^{-1}$, implies
$7.3$ times the limit even at the lower end. The PTA non-detection therefore
excludes GW-driven decay at the measured rate, as for PKS~0537$-$441
(Sect.~\ref{sec:results_rank2}). Nothing in this paper is a measurement of
orbital decay.

The bound $\varepsilon_{\max}$ is one-sided and valid whether or not the drift
is resolved. The bound is built on $|\varepsilon|$, which keeps the bound valid
for either sign. The selection itself adds a caveat: membership requires
$|\varepsilon|+\Delta\varepsilon<0.02\,{\rm yr}^{-1}$, which truncates the drift
distribution by construction, and no inference about the underlying population
of drifts can be drawn from this sample.

We call Eq.~(\ref{eq:epsmax}) an approximate $2\sigma$ bound, not a calibrated
95\% limit. The flux-randomization intervals are not shown to be Gaussian, and
their coverage has not been tested after the sample selection. The response
correction is calibrated down to injected drifts of $0.01\,{\rm yr}^{-1}$, below
which lie the four EM-limited ceilings, $0.0043-0.0065\,{\rm yr}^{-1}$. In this
regime, however, the measurement is biased upward: stationary injections return
a median $|\varepsilon|\simeq0.0012\,{\rm yr}^{-1}$ \citepalias{dinesh2026}.
This bias is conservative for an upper limit, and the four sources remain
EM-limited without the correction.

Every derived quantity scales as a fixed power of $\varepsilon_{\max}$:
$\mathcal{M}_{z,\max}\propto\varepsilon_{\max}^{3/5}$,
$h_{0,\max}\propto\varepsilon_{\max}$ and
$t_{\rm merge,min}\propto\varepsilon_{\max}^{-1}$. A different convention
therefore rescales the ceilings transparently. Adopting the $1\sigma$ bound
$A(|\varepsilon|+\Delta\varepsilon)$ instead would lower $h_{0,\max}$ by
$13-36\%$ and leave every regime assignment of Sect.~\ref{sec:results_joint}
unchanged. The adopted ceilings span
$\varepsilon_{\max}=0.0043-0.0261\,{\rm yr}^{-1}$ across the primary sample and
$0.0138\,{\rm yr}^{-1}$ for Mkn~501. The $1\sigma$ convention is the one used
by \citetalias{dinesh2026} for their period-stability limits $\tau_P^{\rm min}$,
and the two are related by $t_{\rm merge,min}=\tfrac{3}{8}\tau_P^{\rm min}\,
(|\varepsilon|+\Delta\varepsilon)/(|\varepsilon|+2\Delta\varepsilon)$.

Period uncertainties enter only weakly (\ref{app:update}). The
periods are measured to $0.3-1.9\%$, which propagates to less than $3.1\%$ in
$\mathcal{M}_{z,\max}$ and $3.9\%$ in $h_{0,\max}$. We quote central values in
Table~\ref{tab:gw_constraints}, show the period error bars in
Fig.~\ref{fig:plane}, and carry PG~1553+113 ($P_{\rm obs}=2.11\pm0.01$\,yr)
through the text as a worked example.

\subsection{Cross-matching with PTA limits}
\label{sec:crossmatch}

PTA sensitivity is strongly anisotropic, varying by nearly an order of
magnitude across the sky at fixed frequency because of the clustered
distribution of well-timed millisecond pulsars \citep{agazie2023cw}. A
meaningful comparison therefore requires the upper limit evaluated at each
target's own position and frequency. \citet{agazie2023cw} released their 95\%
CW strain upper limits as a function of both sky location and $f_{\rm GW}$, and
\citet{agarwal2026} have since published a catalog of targeted searches for
114 AGN in which EM priors on position, distance and CW frequency tighten the
limits by a median factor of 2.2 relative to all-sky values. That work adopts
$f_{\rm GW}=2/P_{\rm obs}$, exactly the assumption made here, and our targets
can be inserted into the same framework directly.

We define the constraint ratio between the EM strain ceiling and the PTA strain
limit,
\begin{equation}
\mathcal{R}\equiv\frac{h_{0,\max}}{h_{0,\rm PTA}} .
\label{eq:ratio}
\end{equation}
$\mathcal{R}<1$ defines the EM-limited regime, in which the
gamma-ray morphology bounds the binary more tightly than the GW data;
$\mathcal{R}>1$ defines the PTA-limited regime, in which the CW
non-detection excludes part of the mass range that the QPO stability alone
would allow.

We evaluate $h_{0,\rm PTA}$ from the sky- and frequency-resolved 95\% upper
limits released with \citet{agazie2023cw}, tabulated on a HEALPix
$N_{\rm side}=4$ grid (192 pixels, $14.7^\circ$ resolution) in 22 logarithmic
frequency bins spanning $1.0-29.7$\,nHz. Those limits adopt the same factor-2
strain convention as Eq.~(\ref{eq:h0}), and the comparison is
convention-consistent; the identical normalization appears in the CW model of
the accompanying targeted-search codebase \citep{agarwal2026}. Sky anisotropy is
substantial. Within the highest-frequency bin the limit varies by a factor of
$6.2$ across the sky, and a sky-averaged value would misestimate individual
targets badly.

Two limitations of the tabulated product affect this analysis, one of them
minor. First, the frequency grid stops at 29.7\,nHz. The measured periods place
all nine targets in the band $f_{\rm obs}=15.8-30.0$\,nHz, and the six Rank~II
sources at $23.7-27.1$\,nHz. Only PG~1553+113, at $30.0$\,nHz, lies above the
grid, by a factor $1.09$ in frequency relative to the top-bin center at
$27.5$\,nHz. For this source we extrapolate from the top bin using a per-pixel log--log
slope fitted over the last six bins and clipped to $[0,1]$; across that full
slope range $h_{0,\rm PTA}$ varies by $9\%$ and $\mathcal{R}$ by $2.8-3.1$,
and its classification is robust. The shape of the tabulated curve suggests that
a fitted slope is optimistic above the grid (\ref{app:pta}). All other
limits are read directly from the tabulated maps.

Second, none of our targets is among the 114 AGN of \citet{agarwal2026}, which
are periodic quasar candidates from the Catalina survey, two radio-periodic
blazars and 3C~66B. A dedicated analysis of the targets here, with EM priors on
position, distance and frequency, would be new work and would be expected to
tighten the limits by the median factor of $2.2$ that such priors deliver.

We use the \citet{agazie2023cw} maps because they are the only public product
resolved in both sky position and frequency. The targeted analyses of
\citet{agarwal2026} cover only their own targets, and the all-sky searches of
the other arrays \citep[e.g.][]{epta2023cw,pptadr3cw} are not tabulated per sky
position; their sky-averaged limits at $10-30$\,nHz are comparable to the
NANOGrav values used here. An International Pulsar Timing Array combination
resolved in sky position and frequency would be the natural input for a future
version of this analysis.

As a cross-check independent of the CW maps, we also compared each target with
the NANOGrav 15\,yr free spectrum \citep{agazie2023gwb,lamb2023}, modeling the
power in each frequency bin as a power-law background plus one circular binary
at the target's frequency (\ref{app:pta}, Table~\ref{tab:fs}). The
resulting sky-averaged 95\% limits lie within a factor $0.76-1.3$ of the sky median
of the CW map in the same bin. Their differences from $h_{0,\rm PTA}$ therefore
reflect sky position, not method. The free-spectrum limits lead to the same
conclusions as Sect.~\ref{sec:results}. No target is detectable at its catalog
mass, Mkn~501 coming closest at $0.22$ of the limit, and GW-driven decay at the
measured rate exceeds the limit by factors of about $3.7$ for PKS~0537$-$441 and
$11$ for B2~1215+30. We keep $h_{0,\rm PTA}$ as the reference, because the free
spectrum averages over pulsars and carries no information on the source
position.

Applying the median targeted-search gain of $2.2$ uniformly would raise every
$\mathcal{R}$ by that factor; Sect.~\ref{sec:results_joint} gives the effect on
the grouping. For the expected strains of Sect.~\ref{sec:results_test} the gain
is smaller than the mass uncertainty: the central ratio for Mkn~501 would rise
from $0.32$ to $0.71$, against a factor of $3.4$ from the scatter of the
$M_{\rm BH}$--$\sigma_*$ relation alone. The factor of $2.2$ is a median over
the sample of \citet{agarwal2026}, not a limit derived for these sources, and
the actual gain depends on the pulsar distribution near each sky position.

The value of $h_{0,\max}$ in Table~\ref{tab:gw_constraints} is itself
independent of any PTA product, being computed purely from EM quantities: the ceiling is
the strain a targeted search must reach to be informative about that source.

\section{Results}
\label{sec:results}

\input{table_gw_constraints_final.tex}

\subsection{Chirp-mass ceilings and merger times}
\label{sec:results_mass}

Table~\ref{tab:gw_constraints} lists the ceilings derived from the measured
periods and the corrected $2\sigma$ drift bounds. Across the primary sample the
redshifted chirp mass is bounded at
$\mathcal{M}_{z,\max}=(1.3-4.1)\times10^{10}\,M_{\odot}$, and at
$4.1\times10^{10}\,M_{\odot}$ for Mkn~501. These large chirp-mass ceilings are the substance
of the result. For the five targets with a cataloged mass they exceed the chirp
mass of an equal-mass binary of that mass by factors of $5-54$.

At the ceiling masses the binaries would be strongly relativistic, with
$v/c\simeq0.2-0.3$ and separations of a few tens of gravitational radii, where
the leading-order expansion is itself marginal. For the strain ceiling, however,
the 1-PN corrections largely cancel. For an equal-mass binary
they multiply the frequency evolution of Eq.~(\ref{eq:fdot}) by $(1-2.90x)$ and
the dominant waveform amplitude by $(1-2.22x)$, with $x=(v/c)^{2}$. The net
change to Eq.~(\ref{eq:h0max}) is a factor $\simeq1+0.68x$, or $+3$ to $+6\%$ at
the ceiling masses of Table~\ref{tab:gw_constraints}, far from moving any source
across $\mathcal{R}=1$. The constraint is nevertheless best read as a bound on
$h_0$, not as a statement about a physical object of mass
$\mathcal{M}_{z,\max}$.

The corresponding merger-time bounds,
$t_{\rm merge,min}=3/(8\varepsilon_{\max})$, span $14-88$\,yr across the
primary sample and $27$\,yr for Mkn~501. These merger-time bounds are weak in absolute terms.
\citetalias{dinesh2026} quote $\tau_{\rm GW}\equiv|P/\dot P|\simeq7\times10^{3}$\,yr
for a compact SMBBH at their fiducial values; the corresponding coalescence
time, $\tfrac{3}{8}\tau_{\rm GW}$, is $2.6\times10^{3}$\,yr, more than an order
of magnitude above the longest bound here. The two symbols differ by $8/3$ and
are not interchangeable.

\subsection{The EM and GW constraint plane}
\label{sec:results_joint}

\begin{figure*}[t]
\centering
\includegraphics[width=\textwidth]{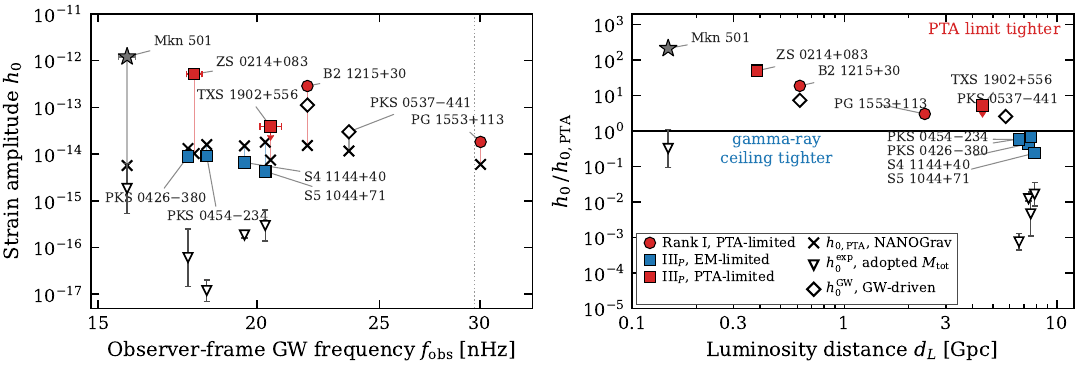}
\caption{EM strain ceilings compared with the localized PTA limits. Left: strain
against observed GW frequency. Colored symbols give the drift-limited ceiling
$h_{0,\max}$, an upper limit, for the primary sample (blue: EM-limited; red:
PTA-limited), joined by thin lines to the localized NANOGrav 15\,yr 95\% upper
limits $h_{0,\rm PTA}$ (crosses; \citealt{agazie2023cw}), which are independent
per-target limits, not a sensitivity curve. Horizontal error bars show the period
uncertainty. Circles mark the Rank~I sources, squares the III$_P$ sources and the
gray star Mkn~501; the arrow on TXS~1902+556 marks a ceiling evaluated at a
redshift lower limit. The dotted line marks the top of the tabulated grid
(29.7\,nHz). Open triangles give the strain of an equal-mass binary of the adopted
total mass, with error bars from the mass uncertainty. Open diamonds give the
strain if GW emission alone drove the measured drift (lower $2\sigma$ end) for the
two shortening drifts above the PTA limit, B2~1215+30 and PKS~0537$-$441. Right:
the same quantities divided by $h_{0,\rm PTA}$, against luminosity distance; the
ceilings give $\mathcal{R}$, and sources below unity are EM-limited.}
\label{fig:plane}
\end{figure*}

The measured periods, $2.11-4.01$\,yr, correspond to
$f_{\rm obs}=15.8-30.0$\,nHz, close to peak PTA sensitivity and almost entirely
inside the tabulated grid. Comparing the ceilings with the localized limits
divides the sample in two (Table~\ref{tab:gw_constraints},
Fig.~\ref{fig:plane}). For S5~1044+71, S4~1144+40, PKS~0454$-$234 and
PKS~0426$-$380 the drift bound is the tighter constraint, with
$\mathcal{R}=0.24$, $0.44$, $0.57$ and $0.68$. For these four sources the
gamma-ray period stability already excludes binaries that the PTA non-detection
still allows. For the other five the PTA limit is the tighter: PG~1553+113
($\mathcal{R}=3.0$), TXS~1902+556 ($<5.2$), B2~1215+30 ($19$), ZS~0214+083
($50$) and Mkn~501 ($210$).

The division follows from $h_{0,\max}\propto\varepsilon_{\max}/d_L$
(Eq.~\ref{eq:h0max}; Fig.~\ref{fig:plane}, right), not from which objects happen to be included. The four
EM-limited sources have the best drift precision in the sample,
$\Delta\varepsilon=0.0009-0.0014\,{\rm yr}^{-1}$, and large distances,
$d_L=6.6-7.9$\,Gpc, and their ceilings are correspondingly low. The
PTA-limited sources are different in one of three ways. B2~1215+30,
ZS~0214+083 and Mkn~501 are nearby ($d_L=0.62$, $0.39$ and $0.15$\,Gpc).
TXS~1902+556 has a less precise drift ($\Delta\varepsilon=0.0062\,{\rm
yr}^{-1}$). PG~1553+113 lies at moderate distance and at the high-frequency end
of the band, where the low ceiling expected from
$h_{0,\max}\propto f_{\rm obs}^{-2}$ is offset by one of the tightest PTA limits
in the sample. The EM channel is thus most competitive for distant, stable
sources and the GW channel for nearby ones.

The division is robust to the conventions of Sect.~\ref{sec:driftceiling}. The
four EM-limited ratios fall to $0.17-0.50$ on the $1\sigma$ bound and to
$0.20-0.56$ on the recovered-space ceilings, which omit the response correction
(Table~\ref{tab:inputs}); no source changes group in either case. The
pixelization of the PTA maps does not change the grouping either. Interpolating
the limits between pixel centers gives $0.28-0.72$ for the four sources, and the
full range over the neighboring pixels is $0.20-0.81$; Table~\ref{tab:inputs}
lists the pixel and frequency bin of every source. A targeted CW search, with
its median gain of $2.2$, would move
PKS~0426$-$380 and PKS~0454$-$234 into the PTA-limited group and bring
S4~1144+40 to unity, while S5~1044+71 would remain EM-limited at $0.52$.

The ratio $\mathcal{R}$ compares two one-sided upper limits and states which
channel currently bounds the system more tightly. The ratio is not a test of the
binary hypothesis, and neither value implies a detection. As noted in
Sect.~\ref{sec:primary}, the EM-limited group consists entirely of III$_P$
sources whose drift is measured over fewer than three cycles.

\subsection{Mass ratio, and what the limits actually test}
\label{sec:results_q}

\input{table_mtot_final.tex}

\subsubsection{Adopted total masses}
\label{sec:masses}

Converting a strain ceiling into a statement about a binary requires the total
mass of the system, whereas the available measurements are black hole masses
$M_{\rm BH}$. The two are not interchangeable, and the mapping between them
depends on the method.

For a mass derived from the stellar velocity dispersion, the relevant question is
what the stars respond to. The sphere of influence of a $\sim10^{9}\,M_{\odot}$
black hole with $\sigma_*\simeq350\,{\rm km\,s^{-1}}$ is
$r_{\rm infl}=GM/\sigma_*^{2}\simeq50$\,pc, whereas a year-scale orbit at that
mass has a semi-major axis of $\sim0.01$\,pc. The separation is smaller than the
sphere of influence by nearly four orders of magnitude, the stellar kinematics
cannot resolve the pair, and $\sigma_*$ responds to the total enclosed mass. For
$\sigma_*$-based masses we therefore set $M_{\rm tot}=M_{\rm BH}$.

A virial mass is different. The broad-line region orbits the black hole that
hosts the accretion disk, and a single-epoch virial estimate traces one
component, not the pair. For these sources we adopt
$M_{\rm tot}=2M_{\rm BH}$, appropriate to the equal-mass case considered
throughout. This choice is conservative in the direction that matters, since the factor
raises the expected strain by $2^{5/3}=3.17$. Both mappings are listed
explicitly in Table~\ref{tab:mtot}, and a reader who prefers a different
assumption can rescale by $(M_{\rm tot}/M_{\rm BH})^{5/3}$. The distinction does
not affect the conclusion of Sect.~\ref{sec:results_test}: the source closest to
testability, Mkn~501, has a $\sigma_*$-based mass.

With that mapping fixed, we prioritize homogeneity of method and adopt the
uniform catalog of \citet{paliya2021}, which supplies virial masses where broad
emission lines are available and $\sigma_*$ masses otherwise, the latter through
the $M_{\rm BH}$--$\sigma_*$ calibration of \citet{gultekin2009}. Five of the
nine targets are covered: S4~1144+40, S5~1044+71, PKS~0426$-$380 and
PKS~0454$-$234 by the virial route, and Mkn~501 by the dispersion route. A
positional cross-match confirms that PG~1553+113, B2~1215+30, TXS~1902+556 and
ZS~0214+083
are genuinely absent and not listed under a variant designation. We do not
assign them fiducial values; Sect.~\ref{sec:results_test} shows that the
conclusion does not require them. Masses derived from intra-day variability
timescales are excluded throughout, since for these objects they scatter over
$10^{7}-10^{10}\,M_{\odot}$ and are not mutually comparable. Published masses for
PG~1553+113, of order $10^{8}-10^{9}\,M_{\odot}$ \citep{tavani2018,adhikari2024},
rest on variability or on binary models; even at $10^{9}\,M_{\odot}$ an
equal-mass binary would give $h_0^{\rm exp}\approx0.018\,h_{0,\rm PTA}$.

The uncertainty on a $\sigma_*$-based mass is dominated not by the measurement
but by the scaling relation itself. The $M_{\rm BH}$--$\sigma_*$ relation of
\citet{gultekin2009} has an intrinsic scatter of $0.44$\,dex for the full galaxy
sample and $0.31$\,dex for ellipticals; the host of Mkn~501 is an elliptical,
and we adopt the latter. Added in quadrature to the measurement error, the $0.31$\,dex scatter gives
a total of $0.32$\,dex, against a measurement-only value of $0.09$\,dex.
Because $h_0\propto M_{\rm tot}^{5/3}$, a $0.32$\,dex mass uncertainty
corresponds to a factor of $3.4$ in expected strain, and this term dominates the
comparison of Sect.~\ref{sec:results_test}. The scatter is propagated explicitly in
Table~\ref{tab:mtot} and shown as error bars in Fig.~\ref{fig:plane}. We do not
apply the scatter to the virial masses, whose quoted uncertainties are already dominated
by the virial-factor calibration.

One documented exception is required, and the exception concerns the source that turns out
to matter most. For Mkn~501 \citet{paliya2021} adopt
$\sigma_*=527\pm12\,{\rm km\,s^{-1}}$, implying
$\log(M_{\rm tot}/M_{\odot})=9.91$. That dispersion is not physically plausible
for an elliptical host: the 11 BL~Lac hosts measured by \citet{barth2003} span
$170-370\,{\rm km\,s^{-1}}$, and even the most massive brightest cluster
galaxies rarely exceed $400\,{\rm km\,s^{-1}}$. Values of this size are a known
failure mode of automated spectral fitting applied to strongly beamed sources,
in which shallow stellar absorption features are not cleanly separated from a
bright and variable non-thermal continuum. We therefore replace the catalog
input for this source with the dedicated calcium-triplet measurement of
\citet{barth2002}, $\sigma_*=372\pm18\,{\rm km\,s^{-1}}$, giving
$\log(M_{\rm tot}/M_{\odot})=9.26$ through the same \citet{gultekin2009}
relation. The independent Fourier-quotient measurement of \citet{falomo2002},
$\sigma_*=291\pm13\,{\rm km\,s^{-1}}$, gives $8.81$ and defines the systematic
uncertainty; the two are discrepant, as those authors note, and we carry both.
The \citet{barth2002} dispersion is the only departure we make from a single catalog: the mass relation, the
calibration and the treatment of every other source are unchanged, and only one
input dispersion is replaced.

\subsubsection{What the limits test}
\label{sec:results_test}

For each source with an adopted mass we compute the strain an equal-mass binary
of that mass would produce and compare that strain with the localized PTA limit
(Table~\ref{tab:mtot}). Within the primary sample the ratios span
$h_0^{\rm exp}/h_{0,\rm PTA}=7.5\times10^{-4}$ for PKS~0454$-$234 to $0.016$ for
S5~1044+71, and for Mkn~501 the ratio is $0.32$. No target reaches unity: the
PTA non-detections do not currently exclude an equal-mass binary in any source,
and the mass-ratio constraint is correspondingly inactive, $q_{\max}=1$
throughout. The drift ceilings are weaker still, exceeding the chirp mass of a
binary of the measured mass by factors of $5-54$.

A population-level comparison supports the same conclusion for the four
targets without a cataloged mass, although this comparison is not independent of black hole
mass inference and we do not present the comparison as such. Inverting the localized limit
gives the total mass $M_{\rm tot}^{\rm req}$ at which an equal-mass binary would
become detectable, a quantity that requires no mass measurement. Across the
nine targets $M_{\rm tot}^{\rm req}=3.6\times10^{9}-3.4\times10^{10}\,M_{\odot}$,
that is $\log(M_{\rm tot}/M_{\odot})=9.56-10.53$. The BL~Lac host galaxies of
\citet{barth2003} span $10^{7.9}-10^{9.2}\,M_{\odot}$. Every required mass lies
above that range, by $0.36$\,dex in the most favorable case and by more than an
order of magnitude in the least. The \citet{barth2003} values are themselves
black hole masses inferred from stellar velocity dispersions, not dynamical
measurements of binary total masses, and this is an external population prior,
not an independent empirical bound. Used as such, the prior indicates that the
four uncovered targets are unlikely to differ qualitatively from those with
measurements.

Mkn~501 is the closest approach, by a wide margin. The source is the nearest target
($d_L=148$\,Mpc) and, among those with a dispersion measurement, the most
massive, and its required mass is the lowest in the sample,
$3.6\times10^{9}\,M_{\odot}$, a factor of $2.0$ above the adopted central value.
The next closest, S5~1044+71, falls short by a factor of $12$ in mass. The
central ratio for Mkn~501 is $h_0^{\rm exp}/h_{0,\rm PTA}=0.32$, but the
$0.32$\,dex mass uncertainty carries the ratio over $0.094-1.1$, and the source is
formally consistent with reaching the PTA limit at the one-sigma level. Two further variations act on top of the intrinsic scatter. The dispersion of \citet{falomo2002}
lowers the central ratio to $0.056$ and that of \citet{barth2002} at the upper
end of its quoted range raises the ratio to $0.90$; combining the dispersion
discrepancy with the intrinsic scatter gives a total span of $0.017-3.0$.

Resolving the disagreement between the two published dispersions would shrink
this span from a factor of $180$ to $11$, but would not settle the question: the
intrinsic scatter of the $M_{\rm BH}$--$\sigma_*$ relation alone leaves
$0.098-1.1$, and only a dynamical or reverberation mass would remove that floor.
A factor of two in total mass, or three in PTA strain sensitivity, would bring
Mkn~501 within reach, but the two are not equivalent in priority: the dispersion
disagreement propagates to a factor of $16$ in $h_0^{\rm exp}$, against the
factor of $2.2$ a targeted CW search would deliver. A modern, aperture-corrected
dispersion for the Mkn~501 host is therefore the first measurement to make; a
targeted search becomes decisive only afterwards. Mkn~501 cannot presently be
placed on one side of the threshold or the other.

Throughout, $\mathcal{R}$ states which upper limit is tighter and does not test
the binary hypothesis. The drift ceilings permit chirp masses of
$10^{10}\,M_{\odot}$ and above, several to tens of times those of binaries of
the measured central masses.

\subsection{When does the EM channel become informative?}
\label{sec:forecast}

\begin{figure}[t]
\centering
\includegraphics[width=\columnwidth]{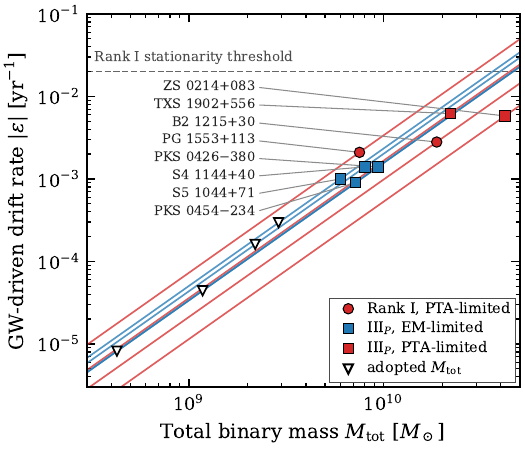}
\caption{Fractional drift rate produced by GW-driven orbital decay of an
equal-mass ($q=1$) binary as a function of total mass, computed at the measured
period and redshift of each primary-sample source, blue for EM-limited and
red for PTA-limited sources as in Fig.~\ref{fig:plane}. Filled symbols mark
each source's achieved precision $\Delta\varepsilon$ over 18.1\,yr (circles: Rank~I;
squares: III$_P$); the EM constraint becomes informative about binaries heavier than the mass at each filled symbol. Open triangles give the drift at the adopted total
mass. The dashed line marks the Rank~I stationarity threshold.}
\label{fig:forecast}
\end{figure}

Section~\ref{sec:results_joint} shows that the drift bound can already be the
tighter of the two upper limits; the bound remains far from the strain of a binary of
realistic mass. We therefore ask what precision would be required for the bound to
reach that regime. Setting $q=1$ in Eq.~(\ref{eq:massratio}) and substituting
into Eq.~(\ref{eq:eps_of_M}) gives the drift that an equal-mass binary of total
mass $M_{\rm tot}$ would produce at each target's measured period and redshift;
the EM channel becomes informative about such a binary once the measurement
uncertainty falls below that drift. The requirements are listed in
Table~\ref{tab:forecast} (\ref{app:update}) and displayed in
Fig.~\ref{fig:forecast}.

For $M_{\rm tot}=10^{9}\,M_{\odot}$ the required precision across the primary
sample is $(0.11-0.73)\times10^{-4}\,{\rm yr}^{-1}$, against drift uncertainties
achieved of $\Delta\varepsilon=0.0009-0.0062\,{\rm yr}^{-1}$.
The scaling is steep, $\varepsilon\propto M_{\rm tot}^{5/3}$, and for
$M_{\rm tot}=3\times10^{9}\,M_{\odot}$ the requirement rises to
$(0.71-4.5)\times10^{-4}\,{\rm yr}^{-1}$, still below the best precision
achieved. Taking the drift uncertainty of a least-squares linear fit at fixed
cadence to scale as $\Delta\varepsilon\propto T_{\rm obs}^{-3/2}$, the baseline
needed to reach the $3\times10^{9}\,M_{\odot}$ threshold ranges from $39$\,yr
(S5~1044+71) to $340$\,yr (ZS~0214+083), with a median of $59$\,yr over the
primary sample. For Mkn~501 the baseline is $370$\,yr. Continued monitoring will turn the
drift constraint into a test of realistic binaries for the most stable, best
measured sources within a few decades; for the least favorable targets that test will
remain out of reach. This forecast assumes that the measurement floor of the
drift, $|\varepsilon|\simeq0.0012\,{\rm yr}^{-1}$ for stationary injections in
\citetalias{dinesh2026}, falls with the baseline in the same way.

\subsection{Rank~II: is the measured drift GW-driven?}
\label{sec:results_rank2}

For the Rank~II sources the drift exceeds the stationarity threshold at its
worst-case bound, and in three of them the drift is resolved. For these sources
Eq.~(\ref{eq:h0max}) can be read in the opposite direction. If the period
evolution were driven by GW emission alone, a binary drifting at the measured
rate would radiate the strain $h_0^{\rm GW}$ given by Eq.~(\ref{eq:h0max}) with
$\varepsilon$ in place of $\varepsilon_{\max}$, independently of its mass. We
evaluate $h_0^{\rm GW}$ at the lower end of the $2\sigma$ interval,
$|\varepsilon|-2\Delta\varepsilon$, which makes $h_0^{\rm GW}$ a lower bound
under that hypothesis, and compare the strain with the localized PTA limit
(Table~\ref{tab:rank2}). The six sources lie at $23.7-27.1$\,nHz, inside the
tabulated grid. No response correction is applied, since the correction would only raise
the drift and strengthen any exclusion.

For PKS~0537$-$441 the PTA non-detection excludes GW-driven decay at the
measured rate. The drift of PKS~0537$-$441, $\varepsilon=-0.0314\pm0.0009\,{\rm yr}^{-1}$, is the
only one in Rank~II with the sign that orbital decay requires, and the sign
alone cannot rule GW-driven decay out; the implied strain exceeds the PTA limit by a
factor of $2.6$. PKS~1502+106 is excluded by the sign of its drift, which is
positive at $20\sigma$. The PTA comparison adds only that a hypothetical decay
with the same absolute drift would exceed the limit by a factor of $1.2$. In
both cases
the required redshifted chirp mass, $(2.4-3.4)\times10^{10}\,M_{\odot}$, also
exceeds the chirp mass of an equal-mass binary of the catalog mass, by factors
of $73$ and $7$, but the PTA statement does not depend on that mass.
TXS~0141+268 is excluded by its sign alone, its drift being positive at
$4.4\sigma$, while the PTA ratio is $0.44$ at the redshift upper limit. For the
remaining three, 3C~66A, PKS~1509+022 and Mkn~421, the drift is not resolved at
$2\sigma$ and no exclusion follows; at $1\sigma$ the strain implied for Mkn~421
would exceed the PTA limit by a factor of $21$.

The result is consistent with the reading of \citetalias{dinesh2026}, in which
the Rank~II drifts are too fast for orbital decay and point to geometric
evolution such as precession. The test sharpens that reading in two ways. The test turns
a qualitative timescale argument into a mass-independent exclusion for the two
sources with the most precisely measured drifts. And the test locates the drift
outside the orbit without excluding the binary itself: if the drift is
non-orbital, for example through the changing emission geometry discussed in
Sect.~\ref{sec:kinematic}, the period could still be orbital, and the
mass-based comparison of Sect.~\ref{sec:results_test} would apply. For the four
Rank~II sources with a cataloged mass that comparison gives no detectable binary
either, the most favorable being Mkn~421 with
$M_{\rm tot}^{\rm req}=5.2\times10^{9}\,M_{\odot}$ against a catalog mass of
$1.1\times10^{9}\,M_{\odot}$.

\subsection{A population constraint from the stochastic background}
\label{sec:results_bg}
The comparisons above test each target individually. The stochastic background
tests instead the population that a target would represent
\citep{sesana2018,holgado2018}. Suppose Mkn~501 is an equal-mass binary of its
catalog mass. Systems like Mkn~501 then have a space density of about one within
148\,Mpc, and their summed signal must lie within the NANOGrav 15\,yr free
spectrum \citep{agazie2023gwb}. Fitting such a population together with a
power-law background gives a 95\% upper limit on the fraction $f_b$ of these
systems that host a binary (\ref{app:bg}, Table~\ref{tab:bg}).

For a constant comoving density to $z=1$, evolution by GW emission and no
correction for beaming, $f_b<0.011$. If the unbeamed parents of the blazars are
$2\Gamma^{2}$ times more numerous, the limit is divided by $2\Gamma^{2}$. A
parent mass three times lower relaxes the limit by $3^{10/3}\simeq39$, and the
95\% lower bound of a density inferred from one object relaxes the limit by
$19.5$.

Most of the constraint comes from the bins at $2-8$\,nHz. The population fills
these bins only if GW emission dominates at wide separations, where gas and
stellar hardening are expected to dominate instead. Using only frequencies at and
above $15.8$\,nHz avoids this assumption and gives $f_b<0.13$ at the catalog
mass, with no constraint at a third of that mass.

The background therefore excludes no individual source. Depending on the
assumptions, the fraction of systems like Mkn~501 whose modulation can be
orbital is limited to below $10^{-4}$ or not limited at all. The test rests on
Mkn~501, the special case of Sect.~\ref{sec:mkn501}; anchoring on the Rank~II
source Mkn~421 instead gives a limit $0.87$ times as large.
NANOGrav finds no significant anisotropy in the 15\,yr background, with a
95\% upper limit of 20\% on the broadband anisotropy relative to the isotropic
power \citep{agazie2023aniso}. For individual sources at known positions, the
localized CW limits of Sect.~\ref{sec:crossmatch} are the more direct test,
and every target lies below its limit at its catalog mass.

\section{Systematic uncertainties}
\label{sec:caveats}

\subsection{Is the QPO period the orbital period?}
\label{sec:mapping}
All results of Sect.~\ref{sec:results} assume an orbital origin: the gamma-ray
modulation recurs once per orbit, its period at Earth is
$P_{\rm obs}=(1+z)P_{\rm orb}$, and $f_{\rm obs}=2/P_{\rm obs}$. This orbital identification is the standard assumption of EM-informed CW searches \citep{agarwal2026}, and the assumption holds
in kinematic orbital models, in which the orbital motion modulates the Doppler
boosting of the jet \citep{kiehlmann2025}. The orbital period is set in the host
frame, and jet kinematics do not compress the orbital period. The alternative is that the
modulation is a precession period. The observed period is then that of a
pattern carried by the jet, compressed by the factor $(1-\beta\cos\theta)$
between emission and arrival times, and that period bears no fixed relation to the
orbital period. Under this interpretation the gamma-ray period does not
determine $f_{\rm GW}$, the comparison with the PTA limits at
$f_{\rm obs}=2/P_{\rm obs}$ does not apply, and the drift ceiling does not
constrain the binary. Because $h_{0,\max}\propto P_{\rm obs}^{2}$, any mapping
in which the GW frequency differs from $2/P_{\rm obs}$ changes the results by
more than a rescaling of frequency: the PTA limit is read at a different
frequency, and the drift no longer measures orbital decay. The period-to-orbit mapping is the dominant systematic of the analysis and is common to every EM-prior CW search.
The alternative is not merely formal: \citet{madero2026} find the QPO of PG~1553+113 to be
achromatic while its individual flares are chromatic, which favors a geometric
origin for the modulation, and \citet{cerruti2027} interpret that of
S5~1044+71 as precession.

\subsection{Non-orbital contributions to the apparent drift}
\label{sec:kinematic}
The mapping of Sect.~\ref{sec:drift} attributes the observed drift to orbital
evolution. Even under the orbital interpretation, the measured drift can
contain a non-orbital term. If the modulation is observed at an emission site
along the jet, the light-travel delay from the binary to that site depends on
the jet speed, the viewing angle and the distance of the site, and a slow
evolution of any of them changes the delay with time and shifts the apparent
period. Our ceilings are therefore bounds on the sum of the orbital and
geometric terms. A cancellation between them would be a fine tuning of the
same kind we reject for gas torques (\ref{app:envecc}), and the bound
remains conservative in practice. The geometric term is the one contribution that existing data could separate: a joint fit of the drift and the evolution of the very long baseline interferometry (VLBI) jet
position angle would isolate the geometric term, and Mkn~501 and PG~1553+113 are
well monitored in this respect. The drifts expected from viscously driven
precession, $0.01-0.03\,{\rm yr}^{-1}$, overlap the larger of our ceilings
directly.

\subsection{Environmental torques and eccentricity}
\label{sec:envecc}
Two further assumptions of the mapping, that GW emission alone drives the period
evolution and that the orbit is circular, are examined in
\ref{app:envecc}. Gas torques from a circumbinary disk compete with GW
emission near $M_{\rm tot}\sim10^{9}\,M_{\odot}$, inside the mass range of our
targets. Inward torques add to the GW-driven drift and leave the ceilings valid;
outward migration could mask a GW-driven decay only through a fine-tuned
cancellation. Both channels predict drifts far below the precision achieved over
18.1\,yr, and the observed stationarity does not discriminate between them.
Eccentricity accelerates the decay and tightens the ceilings, by a factor of five
in strain at $e=0.5$; the circular ceilings are therefore the loosest the data
permit, although an eccentric binary radiates mainly above $2f_{\rm orb}$, where
the PTA limits used here would need to be re-derived.

\subsection{Response of the drift measurement}
\label{sec:attenuation}
Every EM-side ceiling is built from a drift measured on a WWZ ridge.
\citetalias{dinesh2026} find by injection and recovery that a linear drift
measured on the light curve is recovered at $1/1.22$ of its injected value, close
to that value at every period and amplitude tested. Correcting for this response weakens the
ceilings by $1.22^{3/5}=1.13$ in $\mathcal{M}_{z,\max}$ and by $1.22$ in
$h_{0,\max}$. Without the correction (Table~\ref{tab:inputs}),
$\mathcal{R}^{\rm rec}=0.20-0.56$ for the four EM-limited sources, and every
source stays in its group. The response is calibrated down to injected drifts of
$0.01\,{\rm yr}^{-1}$, and below that the correction is an extrapolation; the
measurement floor, $|\varepsilon|\simeq0.0012\,{\rm yr}^{-1}$, is comparable
to the best precision achieved in the sample. The comparison of
Sect.~\ref{sec:results_test} does not involve $\varepsilon$ and is unaffected.

\subsection{Properties inherited from the parent classification}
\label{sec:inheritance}
Three properties of the selection propagate into this analysis and bound what the analysis
can establish.

The first is sample size. The primary sample contains eight sources, two of
them in Rank~I, which is too few to support population-level inference. We
therefore report the division between EM- and PTA-limited targets source by
source and explain the division through Eq.~(\ref{eq:h0max}), without fitting a trend, and
we make no claim about correlations between strain ceiling, redshift or
subclass.

The second is contamination by red noise. \citetalias{dinesh2026} expect about
one of their two Rank~I sources to be a red-noise interloper, and only
PG~1553+113 has a false-alarm probability of a few per cent. Their controls
imply that about two of the six III$_P$ sources are interlopers,
and they expect about half of the Rank~II sources
to be. The strain ceilings are conditional on the orbital interpretation,
and the prior probability that any individual target hosts a binary is
correspondingly low.

The third is purity against astrophysical mimics. Of the injected modulations
from the stationary, drifting and jittered families that \citetalias{dinesh2026}
recover in Rank~I, $83\%$ are stationary. This fraction is conditional on the
families, amplitudes and periods tested, and the fraction is not the probability that a
Rank~I source is driven by a stationary process: the classification identifies
coherent, long-lived and stable modulation, and does not establish dynamical
rigidity. The constraints of Sect.~\ref{sec:results} should accordingly be read
as conditional on the binary interpretation rather than as evidence for that interpretation.

\subsection{Robustness and scope of the constraints}
\label{sec:robustness}
The adopted masses dominate the uncertainty of Sect.~\ref{sec:results_test}
and are not uniform in quality: four primary-sample sources have no cataloged
mass, and for Mkn~501 the two published dispersions span a factor of $16$ in
expected strain, which even at its upper end stays below the PTA limit.

The period ceiling of Eq.~(\ref{eq:pceil}) is a property of the baseline rather
than of the sources, and the ceiling is the reason the primary sample has to reach beyond
Rank~I. At $T_{\rm obs}=25$\,yr the ceiling moves to $4.3$\,yr, the six III$_P$
sources become eligible for the rigidity test without any change to the
pipeline, and the period of Mkn~501 falls below the new ceiling. Since
$h_{0,\max}\propto P_{\rm obs}^{2}$, that extension adds targets at the
long-period end and is worth more to this analysis than the increase in number
alone suggests. The same extension would establish whether the $4.01$\,yr
modulation of Mkn~501 is persistent, which the $1.7$ observed cycles
cannot presently determine.

Finally, TXS~1902+556 has only redshift limits, $0.727<z<0.83$. The ceiling and constraint ratio of TXS~1902+556 are evaluated at the lower limit and are upper bounds; at the
upper limit $\mathcal{R}=4.4$, and the source is PTA-limited across the allowed
range, since the source would move to the EM-limited group only for $z\gtrsim2.8$.

\subsection{Selection effects}
The parent sample is flux-limited and favors bright, persistently detected
blazars, which biases the sample toward strongly Doppler-boosted and plausibly
higher-mass systems \citepalias{dinesh2026}. Cosmological time dilation shapes
the primary sample directly. An intrinsic two-year modulation crosses the period
ceiling of Eq.~(\ref{eq:pceil}) at $z\simeq0.55$, and five of the six III$_P$
sources lie at $z\simeq0.7-1.2$, as \citetalias{dinesh2026} note. The same
distances keep their strain ceilings low, and the EM-limited group of
Sect.~\ref{sec:results_joint} is in this sense a product of the selection as
well as of the measurement. The primary sample contains five BL~Lacs and three
flat-spectrum radio quasars; with eight sources we draw no demographic conclusion. These effects act
on the composition of the sample, not on the per-source limits derived here.

\section{Summary and conclusions}
\label{sec:conclusions}

We have mapped the period stability of the year-scale gamma-ray QPOs of
\citetalias{dinesh2026} onto the parameter space of continuous GW sources. The
primary sample contains eight sources: the two Rank~I sources and the six
III$_P$ sources that fail Rank~I only on a cycle-count criterion that cannot be met at
their periods. Mkn~501 is treated as a special case, and the drifts of the Rank~II
sources are tested for a GW-driven origin. Our main results are as follows.

\begin{enumerate}
\item An upper bound on the drift rate bounds the chirp mass and, because the
chirp mass cancels at leading order, also the GW strain,
$h_{0,\max}=(5/48\pi^{2})\,c\,\varepsilon_{\max}/(d_Lf_{\rm obs}^{2})$
(Eq.~\ref{eq:h0max}). This strain ceiling needs no mass estimate, and 1-PN
corrections change the ceiling by less than $6\%$. The same bound sets a
minimum time to merger, $t_{\rm merge,min}=3/(8\varepsilon_{\max})$.

\item With the measured periods, the $2\sigma$ drift bounds and the measured
drift response, $\mathcal{M}_{z,\max}=(1.3-4.1)\times10^{10}\,M_{\odot}$ and
the merger times exceed $14-88$\,yr across the primary sample. These ceilings lie
well above the chirp masses implied by the measured central masses: the drift
bounds constrain the systems without testing them.

\item Against the pixelized NANOGrav 15\,yr limits the two channels are
complementary. The gamma-ray bound is the tighter for four distant sources with
the most precise drifts, S5~1044+71, S4~1144+40, PKS~0454$-$234 and
PKS~0426$-$380 ($\mathcal{R}=0.24-0.68$). The PTA limit is the tighter for
PG~1553+113, B2~1215+30, TXS~1902+556, ZS~0214+083 and Mkn~501. The division
follows from $h_{0,\max}\propto\varepsilon_{\max}/d_L$ and survives the
alternative drift conventions and the pixelization of the limits. The EM-limited
sources are all III$_P$, about two of which are expected from red noise, and
targeted searches (median gain $2.2$) would move two of them into the
PTA-limited group. Only PG~1553+113 requires extrapolating the published limits,
by a factor $1.09$ in frequency.

\item At their catalog black hole masses no target is testable. The strain of
an equal-mass binary lies below the localized PTA limit in every case, and no
mass-ratio constraint follows. Detection would require total masses of
$10^{9.56}-10^{10.53}\,M_{\odot}$, above those inferred for nearby BL~Lac hosts.
Mkn~501 comes closest, a factor of $2.0$ in mass below the threshold. The
$0.31$\,dex scatter of the $M_{\rm BH}$--$\sigma_*$ relation, however, spreads
its strain ratio over $0.094-1.1$. The mass, not the GW data, dominates the
uncertainty, and only a dynamical or reverberation mass would remove the scatter
floor. For Mkn~501 we replace the catalog dispersion of
$527\,{\rm km\,s^{-1}}$, which is not physically plausible for an elliptical
host.

\item Read in the opposite direction, the strain ceiling turns a measured drift
into a test. The PTA data can test two resolved, shortening drifts, those of
PKS~0537$-$441 (Rank~II) and B2~1215+30 (Rank~I), and the non-detection excludes
GW-driven decay at the measured rate for both, also with the sky-averaged
free-spectrum limits. PKS~1502+106 and TXS~0141+268 are excluded by the sign of
their drifts. The four exclusions support a geometric reading of these drifts, without
excluding a binary whose orbital period is stable beneath a non-orbital drift.

\item No source yet reaches the drift precision needed to detect GW-driven decay
of a $3\times10^{9}\,M_{\odot}$ equal-mass binary. Reaching that precision takes
$39$\,yr of monitoring for S5~1044+71 and a median of $59$\,yr across the
primary sample.

\item The stochastic background excludes no individual source. Anchored on
Mkn~501 at its catalog mass, the background limits the binary fraction of
comparable systems to $f_b<0.011$ for an unbeamed, GW-driven population to
$z=1$. With only frequencies at and above that of Mkn~501 the limit is
$f_b<0.13$, and a parent mass three times lower removes the constraint.
\end{enumerate}

Three EM measurements would address the main limitations
directly. A modern, aperture-corrected stellar velocity dispersion, or a
dynamical mass from integral-field spectroscopy, of the Mkn~501 host would decide
whether Mkn~501 is testable at current PTA sensitivity. Host-galaxy spectroscopy
of PG~1553+113, B2~1215+30, TXS~1902+556 and ZS~0214+083, which have no catalog
mass, and a spectroscopic redshift for PG~1553+113 and TXS~1902+556 would turn
their strain ceilings into tests at known mass and distance. Multi-epoch VLBI jet
position angles, already available for Mkn~501 and PG~1553+113, would separate
geometric from orbital contributions to the measured drifts.

Selecting candidates by the morphology of their gamma-ray light curves thus
gives targeted CW searches a short, vetted list
of sky positions and GW frequencies with quantitative strain ceilings, some
already tighter than the PTA limits, and gives the PTA data drifts to test.
Conditional on the orbital interpretation, the targets are the nanohertz
analogue of verification binaries for the Laser Interferometer Space Antenna, whose sky positions and frequencies are
known from EM observations and for which only the strain remains to be measured
\citep{kupfer2018}. The orbital interpretation is a strong condition. About one of the two Rank~I sources
and two of the six III$_P$ sources are expected from red noise, the
classification establishes stable modulation and not an orbital origin, and
independent reanalyses find global significances consistent with zero for most
gamma-ray periodicity candidates \citep{penil2026revisit}; the prior probability
that any target is a binary is correspondingly low. Nor can a null
result exclude binaries in general, since that would require fixing the
period-to-orbit mapping, the eccentricity, the inclination and the environmental
torque. As \textit{Fermi}-LAT
baselines lengthen and PTA sensitivity improves, these two descending limits will
either yield a multi-messenger detection or exclude circular, GW-driven binaries
above a stated chirp mass in the most stable blazar QPOs.

\section*{Data availability}
All input values and derived quantities needed to reproduce the results are
given in the text, tables and figures of this paper. The localized CW upper limits are the
NANOGrav 15\,yr product \texttt{15yr\_cw\_3d\_limits\_v4.npz}
\citep{agazie2023cw}, distributed in the \texttt{nanograv/15yr\_cw\_analysis}
repository on GitHub. The free-spectrum density estimates are the NANOGrav
15\,yr \texttt{ceffyl} representations, version 2.0.0
(\texttt{doi:10.5281/zenodo.21844115}), and the NANOGrav 15\,yr kernel density
estimate (KDE) representations of the free spectrum
(\texttt{doi:10.5281/zenodo.10344086}). Black hole masses are taken from \citet{paliya2021},
except for Mkn~501, and redshifts from
\citetalias{dinesh2026}.

\section*{Declaration of competing interest}
The authors declare that they have no known competing financial interests or
personal relationships that could have appeared to influence the work reported
in this paper.

\section*{Acknowledgements}
A.~Dom\'inguez acknowledges support from MCIN/AEI under grant
PID2025-171816NB-I00. A.~Dinesh acknowledges support from grant
PID2022-138132NB-C42 (MCIN/AEI/10.13039/501100011033/FEDER, EU), a
UCM-Santander fellowship and UCM FEI-24-0. J.~Garc\'ia-Bellido acknowledges
support from the Spanish Research Project PID2024-159420NB-C43 (MICIU-FEDER) and
the Severo Ochoa Program Project CEX2025-001574-S, funded by
MICIU/AEI/10.13039/501100011033. This work has made use of public
\textit{Fermi} data obtained from the High Energy Astrophysics Science Archive
Research Center (HEASARC), provided by NASA Goddard Space Flight Center. We
specifically acknowledge the Fermi Science Support Center (FSSC) for the
provision of the \textit{Fermi}-LAT Light Curve Repository. We also thank the
NANOGrav Collaboration for the public release of their sky- and
frequency-resolved continuous-wave upper limits.

\appendix
\makeatletter\@addtoreset{table}{section}\makeatother

\section{Derivation of the closed-form strain ceiling}
\label{app:closed}

Write Eq.~(\ref{eq:eps_of_M}) as
\begin{equation}
\left(\frac{G\mathcal{M}_z}{c^{3}}\right)^{5/3}
=\frac{5\,\varepsilon}{96\,\pi^{8/3}f_{\rm obs}^{8/3}} .
\end{equation}
Using $(G\mathcal{M}_z/c^{2})^{5/3}=c^{5/3}(G\mathcal{M}_z/c^{3})^{5/3}$ and
substituting into Eq.~(\ref{eq:h0}),
\begin{align}
h_{0,\max}&=\frac{2}{d_L}\,c^{5/3}
\frac{5\,\varepsilon}{96\,\pi^{8/3}f_{\rm obs}^{8/3}}
\left(\frac{\pi f_{\rm obs}}{c}\right)^{2/3} \nonumber\\
&=\frac{2}{d_L}\,\frac{5\,\varepsilon\,c}{96\,\pi^{2}f_{\rm obs}^{2}}
=\frac{5}{48\pi^{2}}\frac{c\,\varepsilon}{d_L f_{\rm obs}^{2}} .
\end{align}
All dependence on $\mathcal{M}_z$ cancels because the drift constraint and the
strain depend on the chirp mass through the same power, $\mathcal{M}_z^{5/3}$.
Numerically,
\begin{equation}
h_{0,\max}=8.09\times10^{-16}
\left(\frac{\varepsilon}{10^{-3}\,{\rm yr}^{-1}}\right)
\left(\frac{d_L}{1\,{\rm Gpc}}\right)^{-1}
\left(\frac{P_{\rm obs}}{1\,{\rm yr}}\right)^{2} .
\end{equation}
We verified the identity numerically against direct evaluation of
Eqs.~(\ref{eq:Mmax}) and (\ref{eq:h0}), obtaining agreement to a fractional
residual of $6\times10^{-16}$.

\section{Inclination and the PTA limits}
\label{app:pta}

\paragraph{Inclination.}
Blazar jets are launched within a few degrees of the line of sight. If the jet
is aligned with the orbital angular momentum, as expected when the
Bardeen--Petterson effect aligns the inner disk and the primary spin, then the
binary is viewed nearly face-on, $\iota\approx0$. A face-on view does not change the normalization of Eq.~(\ref{eq:h0}); what the face-on view does is remove the inclination
marginalization that PTA upper limits carry. Published limits on $h_0$ assume a
prior uniform in $\cos\iota$, whereas a face-on binary produces a circularly
polarized signal to which a PTA responds more strongly than average at fixed
$h_0$. Applying an inclination-marginalized limit to a known face-on source is
therefore conservative, and the size of that conservatism can be stated. The
PTA response power to a circular binary is
$\kappa(\iota)=(1+\cos^{2}\iota)^{2}/4+\cos^{2}\iota$, equal to $2$ at
$\iota=0$ against $\langle\kappa\rangle=4/5$ for a uniform $\cos\iota$ prior. A
face-on prior therefore tightens the limit by $\sqrt{2/0.8}=1.58$. Combined with the factor $2.2$ available from a targeted search, the total gain is $\simeq3.5$, comparable to
the mass uncertainty identified in Sect.~\ref{sec:results_test} as binding.
The sky-averaged free-spectrum limits below reproduce this factor
(Table~\ref{tab:fs}); applying the factor to the localized CW limits requires the
CW likelihood, a calculation we do not attempt here.

\paragraph{Extrapolation above the grid.}
The physical origin of the curve's shape nonetheless bears on how far any such
extrapolation can be trusted. A CW of strain $h$ induces a timing residual of
amplitude $\delta t\sim h/2\pi f$. Once the noise budget is white, being set by
radiometer noise and by pulse phase jitter, which together floor the achievable
residual rms, the limit therefore scales as $h_{95}\propto f$. The tabulated curve is
shallower, with a fitted high-frequency slope of $+0.35$, because across
$1-30$\,nHz the noise is still in transition: the sky-median limit minimizes
near $8$\,nHz and rises only slowly thereafter, the falling red-noise floor
partly offsetting the $h/f$ response. Above the grid the steeper scaling should
reassert itself: a fitted slope is plausibly optimistic and $m=1$ is the
conservative end, and both are quoted. The band lies far below the Nyquist frequency
of any plausible timing cadence ($\gtrsim193$\,nHz even for monthly sampling),
and aliasing plays no role.

\paragraph{Free-spectrum cross-check.}
The limits $h_0^{\rm FS}$ of Table~\ref{tab:fs} use the common uncorrelated
red-noise free spectrum of the NANOGrav 15\,yr data set (30 bins, $T=16.03$\,yr),
with bins treated as independent. The model adds to a power-law background, with
$\log_{10}A$ uniform in $[-18,-12]$ and slope uniform in $[0,7]$, both
marginalized, the sky-averaged Earth-term residual power of one circular binary,
$\rho^{2}=\kappa(\iota)\,h_0^{2}/(12\pi^{2}f^{2})$, spread over neighboring bins
by the finite-baseline window, with $\kappa=0.8$ averaged over inclination and
$\kappa=2$ face-on. The 95\% limit uses a prior uniform in $h_0$. The conversion
reproduces the published background amplitude, and at $7.65$\,nHz the
free-spectrum limit lies within 11\% of the published sky-averaged CW limit
\citep{agazie2023cw}.

Three caveats apply. The free spectrum is a noise-weighted average over pulsars,
dominated by the best-timed ones, and carries no sky information. The Earth-term
calibration is tested at $7.65$\,nHz, where the background dominates, but not in
the white-noise-dominated band of our targets; including the pulsar term would
tighten every limit by $\sqrt{2}$. Ratios well above unity, such as those of
PKS~0537$-$441 and B2~1215+30, fall in the sparsely sampled tails of the density
estimates, and their direction is secure while their size is approximate.

A per-source Bayes factor is not informative. The bin at $15.8$\,nHz, which
contains Mkn~501, and those at $33.6$ and $35.6$\,nHz carry more power than a
smooth power law predicts, and any source placed there is mildly favored. In the
Mkn~501 bin the largest Bayes factor a source of any strain can reach is $2.0$
for a power law with free slope, $3.4$ for independent bin powers and $19$ for a
power law of slope $13/3$. The value is therefore set by the background model and
not by the source. Only the one-sided statement, that a predicted strain above the limit
is excluded, carries information about the targets.

\input{table_fs_final.tex}


\section{Input parameters and recovered-space ceilings}
\label{app:inputs}
Table~\ref{tab:inputs} collects the morphological parameters taken from
\citetalias{dinesh2026} and used throughout this work, for the primary sample,
Mkn~501 and the Rank~II sources, which allows the analysis to be reproduced
without reference to that paper. Table~\ref{tab:inputs} also gives the recovered-space ceilings, obtained
without the response correction of Eq.~(\ref{eq:epsmax}),
and the PTA map pixel and frequency bin used for
each source. The morphological parameters, signed drifts and ranks are read from
\citetalias{dinesh2026} and checked against its results file; the sky positions
are decoded from the 4FGL names; all other quantities are recomputed here.

\input{table_inputs_final.tex}

\input{table_rank2_final.tex}

\section{Error propagation and scaling of the constraints}
\label{app:update}

The drift ceiling dominates the error budget; the period enters only weakly.
Writing $p\equiv P_{\rm obs}/1\,{\rm yr}$, the constraints scale as
\begin{equation}
\mathcal{M}_{z,\max}\propto\varepsilon_{\max}^{3/5}\,p^{8/5},\quad
h_{0,\max}\propto\varepsilon_{\max}\,p^{2},\quad
t_{\rm merge,min}=\frac{3}{8\varepsilon_{\max}}.
\end{equation}
Propagating the measured period uncertainty gives fractional errors
$\Delta\mathcal{M}_{z,\max}/\mathcal{M}_{z,\max}=\tfrac{8}{5}\,\Delta P/P$ and
$\Delta h_{0,\max}/h_{0,\max}=2\,\Delta P/P$; with the observed periods measured
to $0.3-1.9\%$ these stay below $3.1\%$ and $3.9\%$ respectively, everywhere
subdominant to the drift-ceiling uncertainty. The redshift enters through
$\mathcal{M}_{\max}\propto(1+z)^{-1}$, $f_{\rm obs}$ is unaffected as an observer-frame quantity, and $h_{0,\max}\propto d_L^{-1}$.

\input{table_forecast_final.tex}


\section{Background consistency test}
\label{app:bg}
The anchor of the test of Sect.~\ref{sec:results_bg} is one equal-mass binary of
the catalog mass of Mkn~501, with $h_0=1.8\times10^{-15}$ at $15.8$\,nHz and
$d_L=148$\,Mpc, which sets the space density per logarithmic frequency in its
bin. Circular binaries evolving by GW emission have a number per logarithmic
frequency proportional to $f^{-8/3}$ and a strain proportional to $f^{2/3}$, and
the population spectrum therefore has the slope of a GW-driven background. The
parent population exceeds the observed blazars by the factor $2\Gamma^{2}$, and
the strain power scales as $M^{10/3}$ with the parent mass. The sources fill a
constant comoving density to $z=1$ or a Euclidean volume of radius $0.148$, $1$
or $3$\,Gpc. The residual power per frequency bin is
$1.6\sum h_0^{2}/(12\pi^{2}f^{2})$, averaged over sky and inclination and
including the Earth and pulsar terms, twice the Earth-term factor of
\ref{app:pta}. The likelihood uses the density estimates of the
Hellings--Downs free spectrum \citep{lamb2023}. The model is $f_b$ times the
population plus a power-law background with the priors of \ref{app:pta},
marginalized, and the 95\% limit uses a prior uniform in $f_b$.

Relative to the main case (first row of Table~\ref{tab:bg}, $2\Gamma^{2}=1$), the
limit changes by factors of $0.88$ for independent bin powers in place of the
power-law background, $1.15$ for the uncorrelated common spectrum in place of
the Hellings--Downs spectrum, $0.94$ when the three bins with excess power
($15.8$, $33.6$ and $35.6$\,nHz) are removed, and $0.87$ with Mkn~421 as anchor.
The test is thus insensitive to the background model and to the bins that make a
per-source Bayes factor uninformative (\ref{app:pta}). The test is
sensitive to the frequency range (a factor of $12$), the parent mass, the beaming
factor and the single-object density (a factor of $19.5$). Every parent is given
one mass and an equal mass ratio. A mass function enters through
$\langle M^{10/3}\rangle$, and a few heavy systems can then dominate. The fraction
$f_b$ refers to systems hosting a binary of the anchor's mass at the observed
period; $f_b$ is not comparable with the purity of the classification of
\citetalias{dinesh2026}, which refers to stable modulation, not to binaries.

\input{table_bg_final.tex}

\section{Environmental torques and eccentricity}
\label{app:envecc}

\subsection{Gas torques}
\label{sec:gastorques}
The mapping of Sect.~\ref{sec:drift} attributes all period evolution to
gravitational radiation. At the separations implied by year-scale periods this attribution is not automatic. For $M_{\rm tot}=10^{9}\,M_{\odot}$ and
$P_{\rm rest}=2$\,yr the semi-major axis is $a\simeq7.7\times10^{-3}$\,pc, or
$\sim160\,r_g$, well inside the regime where a circumbinary disk can still
exchange angular momentum with the binary. The competition between viscous and
GW-driven decay across the disk has been mapped in detail
\citep{haiman2009,cuadra2009}. Comparing the GW decay time with the
viscous time of a thin disk,
$t_{\rm visc}\simeq[\alpha(H/R)^{2}\Omega]^{-1}$, gives
$t_{\rm visc}\simeq3\times10^{4}$\,yr for $\alpha=0.1$ and $H/R=0.01$,
independent of mass at fixed period, against
$\tau_{\rm GW}\simeq3\times10^{4}$\,yr for the same binary. The two are
therefore comparable at $M_{\rm tot}\sim10^{9}\,M_{\odot}$, with gas torques
dominating below that mass and GW emission above that mass: the transition falls inside
the mass range spanned by our targets.
Interpreting $\varepsilon_{\max}$ as a purely
GW-driven ceiling is thus self-consistent only for the more massive members of
the sample.

Two consequences follow. First, if gas torques drive the binary inwards they add
to the GW-driven drift. Attributing the entire observed bound to GW emission then
overestimates the GW contribution and $\mathcal{M}_{z,\max}$ remains a valid
upper limit. If instead the circumbinary disk drives net outward
migration, as hydrodynamical simulations find for a range of disk thicknesses
and mass ratios \citep[e.g.][]{munoz2019,duffell2020,tiede2020}, the two effects partially cancel
and an observed stationarity could in principle mask a larger GW-driven decay;
the ceiling would then be violated. We regard the fine tuning required for
near-exact cancellation as unlikely, but the ceilings are conditional on the
sign of the environmental torque, not merely on its magnitude.

Second, and more usefully, both mechanisms predict drift rates far below what
is measurable. The gas-driven rate is
$|\varepsilon_{\rm gas}|\sim t_{\rm visc}^{-1}\sim3\times10^{-5}\,{\rm
yr}^{-1}$ for the parameters above, and the GW-driven rate for the same binary
is $\sim3\times10^{-5}\,{\rm yr}^{-1}$, both one to two orders of magnitude
below the precision achieved over 18.1\,yr
($\Delta\varepsilon=0.0009-0.0062\,{\rm yr}^{-1}$). The
observed stationarity of the primary sample is therefore the expected outcome
under either driver, and by itself does not discriminate between them. Only for
a thicker or more rapidly accreting disk ($H/R\gtrsim0.03$, giving
$|\varepsilon_{\rm gas}|\sim3\times10^{-4}\,{\rm yr}^{-1}$) does the gas
channel approach detectability, which is consistent with the interpretation of
the Rank~II population as viscously evolving geometries \citepalias{dinesh2026}.

\subsection{Eccentricity}
\label{sec:ecc}
We assume circular orbits. A binary of eccentricity $e$ decays faster than a
circular binary of the same semi-major axis by the Peters enhancement factor
\citep{peters1964}
\begin{equation}
F(e)=\left(1-e^{2}\right)^{-7/2}
\left(1+\tfrac{73}{24}e^{2}+\tfrac{37}{96}e^{4}\right) ,
\label{eq:Fe}
\end{equation}
and $\varepsilon\propto\mathcal{M}_z^{5/3}F(e)$. At fixed observational
ceiling $\varepsilon_{\max}$ the derived limits scale as
\begin{equation}
\frac{\mathcal{M}_{z,\max}(e)}{\mathcal{M}_{z,\max}(0)}=F(e)^{-3/5},
\qquad
\frac{h_{0,\max}(e)}{h_{0,\max}(0)}=F(e)^{-1} ,
\label{eq:ecc_scaling}
\end{equation}
the second following because $h_{0,\max}\propto\mathcal{M}_{z,\max}^{5/3}$ in
Eq.~(\ref{eq:h0max}). Numerically, $F=1.78$, $4.88$ and $27.3$ at $e=0.3$,
$0.5$ and $0.7$, and the chirp-mass ceilings tighten by factors of $0.71$,
$0.39$ and $0.14$ and the strain ceilings by $0.56$, $0.20$ and $0.037$.
Neglecting eccentricity is therefore conservative for the drift-derived upper
limit: our quoted ceilings are the loosest permitted by the data. Neglecting eccentricity is not
necessarily conservative for the detection problem, since the PTA waveform model
assumes circularity.

Two caveats attach. First, an eccentric binary radiates over harmonics
$n f_{\rm orb}$ with the power peaking near
$n_{\rm peak}\simeq2(1+e)^{1.1954}(1-e^{2})^{-3/2}$ \citep{wen2003}, which
gives $n_{\rm peak}\simeq3.2$, $5.0$ and $10.4$ at the same eccentricities. The
identification $f_{\rm obs}=2/P_{\rm obs}$ then no longer locates the dominant
emission, and the PTA limits we use, which assume circularity, would need to be
re-derived. Second, the steepness of $F(e)$ turns the observed stationarity
into a weak constraint on eccentricity itself: for
$M_{\rm tot}=3\times10^{9}\,M_{\odot}$, $q=1$ and $P_{\rm obs}=2$\,yr the
predicted drift rises from $2.9\times10^{-4}\,{\rm yr}^{-1}$ at $e=0$ to
$1.4\times10^{-3}\,{\rm yr}^{-1}$ at $e=0.5$ and
$7.8\times10^{-3}\,{\rm yr}^{-1}$ at $e=0.7$, the latter two exceeding the
best drift precision achieved in the sample. A massive, strongly eccentric
binary would thus have revealed itself through measurable period evolution, and
the stationarity selection disfavors that corner of parameter space independently of
the smooth-modulation requirement built into the morphological criteria.

\bibliographystyle{aa}
\bibliography{references}

\end{document}

%% file: table_gw_constraints_final.tex
\begin{table*}[t]
\centering
\caption{GW constraints derived from the morphological stationarity of the primary sample and of Mkn~501. Sky positions are decoded from the 4FGL designation. The drift ceiling is $\varepsilon_{\max}=1.22\,(|\varepsilon|+2\Delta\varepsilon)$, the $2\sigma$ bound built from the signed drift $\varepsilon$ and the worst-case half-width $\Delta\varepsilon$ of \citetalias{dinesh2026} and corrected for the measured drift response. $\mathcal{M}_{z,\max}$ follows from Eq.~(\ref{eq:Mmax}), $h_{0,\max}$ from Eq.~(\ref{eq:h0max}) and $t_{\rm merge,min}=3/(8\varepsilon_{\max})$ from Eq.~(\ref{eq:tmerge}). Period uncertainties propagate to $\le3.1\%$ on $\mathcal{M}_{z,\max}$ and $\le3.9\%$ on $h_{0,\max}$ and are omitted. $h_{0,\rm PTA}$ is the localized 95\% NANOGrav 15\,yr upper limit at the target position and frequency \citep{agazie2023cw}; the entry marked $\dagger$ lies above the top tabulated frequency bin and is extrapolated. $\mathcal{R}=h_{0,\max}/h_{0,\rm PTA}$; $\mathcal{R}<1$ means the drift bound is the tighter of the two. $^{\ast}$Rank~III$_P$ sources of \citetalias{dinesh2026}, which meet every Rank~I criterion except the cycle count. $^{\ddagger}$Special case. For TXS~1902+556 only limits on $z$ are available ($0.727<z<0.83$); its $h_{0,\max}$ and $\mathcal{R}$ are evaluated at the lower limit and are upper bounds.}
\label{tab:gw_constraints}
\footnotesize
\setlength{\tabcolsep}{3pt}
\begin{tabular}{lccccccccccccc}
\hline\hline
Association & $\alpha$ & $\delta$ & $z$ & $P_{\rm obs}$ & $f_{\rm obs}$ & $\varepsilon$ & $\Delta\varepsilon$ & $\varepsilon_{\max}$ & $\mathcal{M}_{z,\max}$ & $h_{0,\max}$ & $h_{0,\rm PTA}$ & $\mathcal{R}$ & $t_{\rm merge,min}$ \\
 & [deg] & [deg] & & [yr] & [nHz] & [yr$^{-1}$] & [yr$^{-1}$] & [yr$^{-1}$] & [$10^{10}M_\odot$] & & & & [yr] \\
\hline
PG 1553+113 & $238.92$ & $+11.18$ & $0.433$ & $2.11$ & $30.0$ & $-0.0057$ & $0.0021$ & $0.0121$ & $1.3$ & $1.8\times10^{-14}$ & $6.01\times10^{-15}$$^{\dagger}$ & $3.0$ & $31$ \\
B2 1215+30 & $184.47$ & $+30.12$ & $0.131$ & $2.89$ & $21.9$ & $-0.0158$ & $0.0028$ & $0.0261$ & $3.5$ & $2.9\times10^{-13}$ & $1.53\times10^{-14}$ & $19$ & $14$ \\
S4 1144+40$^{\ast}$ & $176.72$ & $+39.97$ & $1.09$ & $3.24$ & $19.6$ & $-0.0019$ & $0.0014$ & $0.0057$ & $1.7$ & $6.6\times10^{-15}$ & $1.51\times10^{-14}$ & $0.44$ & $65$ \\
S5 1044+71$^{\ast}$ & $162.10$ & $+71.72$ & $1.15$ & $3.12$ & $20.3$ & $+0.0015$ & $0.0010$ & $0.0043$ & $1.3$ & $4.3\times10^{-15}$ & $1.80\times10^{-14}$ & $0.24$ & $88$ \\
TXS 1902+556$^{\ast}$ & $285.80$ & $+55.67$ & $>0.727$ & $3.09$ & $20.5$ & $-0.0060$ & $0.0062$ & $0.0224$ & $3.6$ & $<$$3.9\times10^{-14}$ & $7.45\times10^{-15}$ & $<$$5.2$ & $17$ \\
ZS 0214+083$^{\ast}$ & $34.30$ & $+8.62$ & $0.085$ & $3.55$ & $17.9$ & $-0.0044$ & $0.0058$ & $0.0195$ & $4.1$ & $5.1\times10^{-13}$ & $1.03\times10^{-14}$ & $50$ & $19$ \\
PKS 0426$-$380$^{\ast}$ & $67.15$ & $-37.93$ & $1.111$ & $3.59$ & $17.7$ & $+0.0025$ & $0.0014$ & $0.0065$ & $2.2$ & $9.0\times10^{-15}$ & $1.32\times10^{-14}$ & $0.68$ & $58$ \\
PKS 0454$-$234$^{\ast}$ & $74.25$ & $-23.40$ & $1.003$ & $3.47$ & $18.3$ & $-0.0033$ & $0.0009$ & $0.0062$ & $2.0$ & $9.1\times10^{-15}$ & $1.60\times10^{-14}$ & $0.57$ & $60$ \\
\hline
Mkn 501$^{\ddagger}$ & $253.45$ & $+39.75$ & $0.0336$ & $4.01$ & $15.8$ & $+0.0027$ & $0.0043$ & $0.0138$ & $4.1$ & $1.2\times10^{-12}$ & $5.69\times10^{-15}$ & $210$ & $27$ \\
\hline
\end{tabular}
\end{table*}

%% file: table_mtot_final.tex
\begin{table*}[t]
\centering
\caption{Black hole masses and the comparison with the localized PTA limits. $M_{\rm BH}$ is the catalog mass of \citet{paliya2021}, except for Mkn~501, which uses the calcium-triplet dispersion of \citet{barth2002}. $\sigma_{\log M}$ combines, for $\sigma_*$ masses, the measurement uncertainty with the $0.31$\,dex intrinsic scatter of the \citet{gultekin2009} relation for ellipticals. $M_{\rm tot}/M_{\rm BH}$ is unity for $\sigma_*$ masses, which trace the total enclosed mass, and two for virial masses, which trace the single black hole hosting the broad-line region. $h_0^{\rm exp}$ is the strain an equal-mass binary of total mass $M_{\rm tot}$ would produce, and the Range column propagates $\sigma_{\log M}$ through $h_0\propto M_{\rm tot}^{5/3}$. $M_{\rm tot}^{\rm req}$ is the total mass at which $h_0^{\rm exp}$ would reach the PTA limit. The indented rows give Mkn~501 under the alternative dispersions of \citet{barth2002} (upper end of its quoted range) and \citet{falomo2002}. $^{\ast}$,$^{\ddagger}$ As in Table~\ref{tab:gw_constraints}.}
\label{tab:mtot}
\footnotesize
\setlength{\tabcolsep}{2.5pt}
\renewcommand{\arraystretch}{1.25}
\begin{tabular}{lcccccccccc}
\hline\hline
Association & $M_{\rm BH}$ & $\sigma_{\log M}$ & Method & $M_{\rm tot}/$ & $M_{\rm tot}$ & $h_0^{\rm exp}$ & $h_{0,\rm PTA}$ & $h_0^{\rm exp}/$ & Range & $M_{\rm tot}^{\rm req}$ \\
 & [$M_\odot$] & [dex] & & $M_{\rm BH}$ & [$M_\odot$] & & & $h_{0,\rm PTA}$ & & [$M_\odot$] \\
\hline
PG 1553+113 & \multicolumn{6}{c}{not in the catalog} & $6.01\times10^{-15}$ & \dots & \dots & $1.1\times10^{10}$  \\
B2 1215+30 & \multicolumn{6}{c}{not in the catalog} & $1.53\times10^{-14}$ & \dots & \dots & $1.2\times10^{10}$  \\
S4 1144+40$^{\ast}$ & $1.1\times10^{9}$ & $0.04$ & virial & $2$ & $2.2\times10^{9}$ & $1.9\times10^{-16}$ & $1.51\times10^{-14}$ & $0.012$ & $0.011$--$0.014$ & $3.1\times10^{10}$  \\
S5 1044+71$^{\ast}$ & $1.4\times10^{9}$ & $0.20$ & virial & $2$ & $2.9\times10^{9}$ & $3.0\times10^{-16}$ & $1.80\times10^{-14}$ & $0.016$ & $0.0076$--$0.036$ & $3.4\times10^{10}$  \\
TXS 1902+556$^{\ast}$ & \multicolumn{6}{c}{not in the catalog} & $7.45\times10^{-15}$ & \dots & \dots & $>$$1.8\times10^{10}$  \\
ZS 0214+083$^{\ast}$ & \multicolumn{6}{c}{not in the catalog} & $1.03\times10^{-14}$ & \dots & \dots & $8.3\times10^{9}$  \\
PKS 0426$-$380$^{\ast}$ & $5.9\times10^{8}$ & $0.37$ & virial & $2$ & $1.2\times10^{9}$ & $6.1\times10^{-17}$ & $1.32\times10^{-14}$ & $0.0046$ & $0.0011$--$0.019$ & $3.0\times10^{10}$  \\
PKS 0454$-$234$^{\ast}$ & $2.1\times10^{8}$ & $0.14$ & virial & $2$ & $4.3\times10^{8}$ & $1.2\times10^{-17}$ & $1.60\times10^{-14}$ & $0.00075$ & $0.00044$--$0.0013$ & $3.2\times10^{10}$  \\
\hline
Mkn 501$^{\ddagger}$ & $1.8\times10^{9}$ & $0.32$ & $\sigma_*$ (Ca) & $1$ & $1.8\times10^{9}$ & $1.8\times10^{-15}$ & $5.69\times10^{-15}$ & $0.32$ & $0.094$--$1.1$ & $3.6\times10^{9}$  \\
\quad \citet{barth2002}, upper end & $3.4\times10^{9}$ & \dots & $\sigma_*$ & $1$ & $3.4\times10^{9}$ & $5.2\times10^{-15}$ & $5.69\times10^{-15}$ & $0.90$ & \dots & $3.6\times10^{9}$  \\
\quad \citet{falomo2002} & $6.4\times10^{8}$ & \dots & $\sigma_*$ & $1$ & $6.4\times10^{8}$ & $3.2\times10^{-16}$ & $5.69\times10^{-15}$ & $0.056$ & \dots & $3.6\times10^{9}$  \\
\hline
\end{tabular}
\tablefoot{For TXS~1902+556, $M_{\rm tot}^{\rm req}$ is evaluated at its redshift lower limit and is a lower bound.}
\end{table*}

%% file: table_fs_final.tex
\begin{table}[!h]
\centering
\caption{Free-spectrum cross-check of the PTA strain limits. $h_{0,\rm PTA}$ is the localized CW limit of Table~\ref{tab:gw_constraints} and $\tilde h_{\rm CW}$ the median of the CW limit map over the sky in the same frequency bin. $h_0^{\rm FS}$ is the sky-averaged 95\% limit from the NANOGrav 15\,yr free spectrum, averaged over inclination (face-on in parentheses). The last column gives $h_0^{\rm exp}/h_0^{\rm FS}$ for the cataloged masses and, in italics, $h_0^{\rm GW}/h_0^{\rm FS}$ for GW-driven decay at the lower $2\sigma$ end of a resolved negative drift. $^{\dagger}$Top bin; the source lies above the grid. $^{\ast}$,$^{\ddagger}$ As in Table~\ref{tab:gw_constraints}.}
\label{tab:fs}
\footnotesize
\setlength{\tabcolsep}{3pt}
\begin{tabular}{lccccc}
\hline\hline
 Association & $f_{\rm obs}$ & $h_{0,\rm PTA}$ & $\tilde h_{\rm CW}$ & $h_0^{\rm FS}$ & Ratio  \\
 & [nHz] & [$10^{-15}$] & [$10^{-15}$] & [$10^{-15}$] & \\
\hline
 PG 1553+113 & $30.0$ & $6.0$ & $8.6$$^{\dagger}$ & $11.4$ ($7.2$) & \textit{0.20}  \\
 B2 1215+30 & $21.9$ & $15.3$ & $10.2$ & $10.1$ ($6.4$) & \textit{11}  \\
 S4 1144+40$^{\ast}$ & $19.6$ & $15.1$ & $11.0$ & $9.0$ ($5.7$) & $0.021$  \\
 S5 1044+71$^{\ast}$ & $20.3$ & $18.0$ & $11.0$ & $9.2$ ($5.8$) & $0.032$  \\
 TXS 1902+556$^{\ast}$ & $20.5$ & $7.5$ & $11.0$ & $9.3$ ($5.9$) & \dots \\
 ZS 0214+083$^{\ast}$ & $17.9$ & $10.3$ & $6.5$ & $5.9$ ($3.7$) & \dots \\
 PKS 0426$-$380$^{\ast}$ & $17.7$ & $13.2$ & $6.5$ & $5.9$ ($3.7$) & $0.010$  \\
 PKS 0454$-$234$^{\ast}$ & $18.3$ & $16.0$ & $6.5$ & $6.4$ ($4.1$) & $0.0019$; \textit{0.34}  \\
\hline
 Mkn 501$^{\ddagger}$ & $15.8$ & $5.7$ & $8.6$ & $8.4$ ($5.3$) & $0.22$  \\
\hline
 TXS 0141+268 & $26.4$ & $13.3$ & $8.6$ & $7.2$ ($4.5$) & \dots \\
 3C 66A & $27.1$ & $20.7$ & $8.6$ & $8.5$ ($5.4$) & \dots \\
 PKS 1509+022 & $26.5$ & $6.4$ & $8.6$ & $7.3$ ($4.6$) & $0.0014$  \\
 PKS 0537$-$441 & $23.6$ & $11.7$ & $10.2$ & $8.1$ ($5.1$) & $0.0029$; \textit{3.7}  \\
 PKS 1502+106 & $25.8$ & $5.8$ & $8.6$ & $6.7$ ($4.3$) & $0.041$  \\
 Mkn 421 & $24.1$ & $14.8$ & $10.2$ & $7.8$ ($4.9$) & $0.15$  \\
\hline
\end{tabular}
\end{table}

%% file: table_inputs_final.tex
\begin{table*}[t]
\centering
\caption{Input parameters from \citetalias{dinesh2026} and recovered-space ceilings. Uncertainties are the worst-case half-widths of the flux-randomization interval. The recovered-space columns omit the $1.22$ drift-response correction, $\varepsilon^{\rm rec}_{\max}=|\varepsilon|+2\Delta\varepsilon$, and are a lower envelope on the adopted ceilings of Table~\ref{tab:gw_constraints}. Pixel is the RING-ordered HEALPix ($N_{\rm side}=4$) pixel and Bin the zero-indexed frequency bin of the NANOGrav 15\,yr CW limit maps used for each source; $^{\dagger}$extrapolated above the top bin. $^{\ast}$,$^{\ddagger}$ As in Table~\ref{tab:gw_constraints}.}
\label{tab:inputs}
\footnotesize
\setlength{\tabcolsep}{2pt}
\begin{tabular}{lcccccccccccc}
\hline\hline
Association & Rank & $P_{\rm obs}$ & $Q$ & $\varepsilon$ & $\sigma_{\ln P}$ & $\Pi$ & $N_{\rm active}$ & Pixel & Bin & $\varepsilon^{\rm rec}_{\max}$ & $h^{\rm rec}_{0,\max}$ & $\mathcal{R}^{\rm rec}$ \\
 & & [yr] & & [yr$^{-1}$] & & & & & & [yr$^{-1}$] & & \\
\hline
PG 1553+113 & I & $2.11\pm0.01$ & $10.2\pm0.6$ & $-0.0057\pm0.0021$ & $0.0150\pm0.0057$ & $1.00\pm0.01$ & $5.73$ & 83 & 21$^{\dagger}$ & $0.0099$ & $1.5\times10^{-14}$ & $2.5$  \\
B2 1215+30 & I & $2.89\pm0.02$ & $5.2\pm0.3$ & $-0.0158\pm0.0028$ & $0.0200\pm0.0052$ & $1.01\pm0.01$ & $3.44$ & 48 & 20 & $0.0214$ & $2.3\times10^{-13}$ & $15$  \\
S4 1144+40$^{\ast}$ & III$_P$ & $3.24\pm0.01$ & $4.6\pm0.1$ & $-0.0019\pm0.0014$ & $0.0119\pm0.0017$ & $1.03\pm0.01$ & $2.79$ & 31 & 19 & $0.0047$ & $5.4\times10^{-15}$ & $0.36$ \\
S5 1044+71$^{\ast}$ & III$_P$ & $3.12\pm0.01$ & $4.25\pm0.05$ & $+0.0015\pm0.0010$ & $0.0097\pm0.0006$ & $0.97\pm0.01$ & $2.84$ & 7 & 19 & $0.0035$ & $3.5\times10^{-15}$ & $0.20$ \\
TXS 1902+556$^{\ast}$ & III$_P$ & $3.09\pm0.06$ & $4.1\pm0.3$ & $-0.0060\pm0.0062$ & $0.0332\pm0.0103$ & $0.95\pm0.02$ & $2.85$ & 21 & 19 & $0.0184$ & $3.2\times10^{-14}$ & $4.3$  \\
ZS 0214+083$^{\ast}$ & III$_P$ & $3.55\pm0.05$ & $3.6\pm0.3$ & $-0.0044\pm0.0058$ & $0.0057\pm0.0048$ & $0.99\pm0.01$ & $2.23$ & 89 & 18 & $0.0160$ & $4.2\times10^{-13}$ & $41$  \\
PKS 0426$-$380$^{\ast}$ & III$_P$ & $3.59\pm0.02$ & $3.3\pm0.1$ & $+0.0025\pm0.0014$ & $0.0033\pm0.0013$ & $1.00\pm0.01$ & $2.17$ & 139 & 18 & $0.0053$ & $7.3\times10^{-15}$ & $0.56$ \\
PKS 0454$-$234$^{\ast}$ & III$_P$ & $3.47\pm0.01$ & $3.2\pm0.1$ & $-0.0033\pm0.0009$ & $0.0038\pm0.0008$ & $1.00\pm0.01$ & $2.35$ & 123 & 18 & $0.0051$ & $7.5\times10^{-15}$ & $0.47$ \\
\hline
Mkn 501$^{\ddagger}$ & III$_Q$ & $4.01\pm0.06$ & $2.3\pm0.2$ & $+0.0027\pm0.0043$ & $0.0052\pm0.0017$ & $1.02\pm0.07$ & $1.70$ & 35 & 17 & $0.0113$ & $1.0\times10^{-12}$ & $170$  \\
\hline
TXS 0141+268 & II & $2.40\pm0.18$ & $6.5\pm0.7$ & $+0.0445\pm0.0101$ & $0.0634\pm0.0253$ & $1.02\pm0.23$ & $>3$ & 41 & 21 & \dots & \dots & \dots \\
3C 66A & II & $2.34\pm0.07$ & $6.0\pm1.1$ & $+0.0174\pm0.0105$ & $0.0124\pm0.0528$ & $0.83\pm0.15$ & $>3$ & 25 & 21 & \dots & \dots & \dots \\
PKS 1509+022 & II & $2.39\pm0.13$ & $6.0\pm1.8$ & $+0.0050\pm0.0208$ & $0.0269\pm0.0534$ & $0.92\pm0.24$ & $>3$ & 98 & 21 & \dots & \dots & \dots \\
PKS 0537$-$441 & II & $2.68\pm0.01$ & $5.6\pm0.2$ & $-0.0314\pm0.0009$ & $0.0340\pm0.0041$ & $1.04\pm0.02$ & $>3$ & 155 & 20 & \dots & \dots & \dots \\
PKS 1502+106 & II & $2.46\pm0.01$ & $5.5\pm0.2$ & $+0.0227\pm0.0011$ & $0.0147\pm0.0014$ & $0.88\pm0.02$ & $>3$ & 82 & 21 & \dots & \dots & \dots \\
Mkn 421 & II & $2.63\pm0.02$ & $5.2\pm0.2$ & $+0.0183\pm0.0109$ & $0.0595\pm0.0174$ & $0.92\pm0.01$ & $>3$ & 31 & 20 & \dots & \dots & \dots \\
\hline
\end{tabular}
\end{table*}

%% file: table_rank2_final.tex
\begin{table*}[t]
\centering
\caption{Test of a GW origin for the measured drift of the Rank~II sources of \citetalias{dinesh2026}. $\varepsilon$ is the signed drift and $\Delta\varepsilon$ its worst-case half-width; GW-driven decay requires $\varepsilon<0$. $h_0^{\rm GW}$ is the strain a circular binary would radiate if GW emission alone drove the drift, evaluated through Eq.~(\ref{eq:h0max}) at the lower end of the $2\sigma$ drift interval, $|\varepsilon|-2\Delta\varepsilon$, and is therefore a lower bound under that hypothesis; a sign exclusion likewise requires $\varepsilon-2\Delta\varepsilon>0$. Where the ratio to the localized PTA limit exceeds unity, the PTA non-detection excludes GW-driven decay at the measured rate, independently of the sign and of any mass estimate. $\mathcal{M}_z^{\rm GW}$ is the redshifted chirp mass the same hypothesis requires; $M_{\rm tot}$ is the catalog mass mapped as in Table~\ref{tab:mtot}. TXS~0141+268 has only an upper limit on $z$, at which its strain is evaluated (the smallest strain allowed).}
\label{tab:rank2}
\footnotesize
\setlength{\tabcolsep}{3pt}
\begin{tabular}{lccccccccccl}
\hline\hline
Association & $z$ & $P_{\rm obs}$ & $f_{\rm obs}$ & $\varepsilon$ & $\Delta\varepsilon$ & $\mathcal{M}_z^{\rm GW}$ & $M_{\rm tot}$ & $h_0^{\rm GW}$ & $h_{0,\rm PTA}$ & $h_0^{\rm GW}/h_{0,\rm PTA}$ & GW-driven drift \\
 & & [yr] & [nHz] & [yr$^{-1}$] & [yr$^{-1}$] & [$M_\odot$] & [$M_\odot$] & & & & \\
\hline
TXS 0141+268 & $<2.38$ & $2.40$ & $26.4$ & $+0.0445$ & $0.0101$ & $2.5\times10^{10}$ & \dots & $5.9\times10^{-15}$ & $1.33\times10^{-14}$ & $0.44$ & excluded (sign) \\
3C 66A & $0.34$ & $2.34$ & $27.1$ & $+0.0174$ & $0.0105$ & \dots & \dots & $0$ & $2.07\times10^{-14}$ & $0$ & not excluded \\
PKS 1509+022 & $0.22$ & $2.39$ & $26.5$ & $+0.0050$ & $0.0208$ & \dots & $1.9\times10^{8}$ & $0$ & $6.39\times10^{-15}$ & $0$ & not excluded \\
PKS 0537$-$441 & $0.892$ & $2.68$ & $23.6$ & $-0.0314$ & $0.0009$ & $3.4\times10^{10}$ & $5.6\times10^{8}$ & $3.0\times10^{-14}$ & $1.17\times10^{-14}$ & $2.6$ & excluded (PTA) \\
PKS 1502+106 & $1.838$ & $2.46$ & $25.8$ & $+0.0227$ & $0.0011$ & $2.4\times10^{10}$ & $2.7\times10^{9}$ & $7.2\times10^{-15}$ & $5.76\times10^{-15}$ & $1.2$ & excluded (sign, PTA) \\
Mkn 421 & $0.031$ & $2.63$ & $24.1$ & $+0.0183$ & $0.0109$ & \dots & $1.1\times10^{9}$ & $0$ & $1.48\times10^{-14}$ & $0$ & not excluded \\
\hline
\end{tabular}
\end{table*}

%% file: table_forecast_final.tex
\begin{table}[!h]
\centering
\caption{Drift precision required for the EM constraint to become informative. Columns 3--5 give the drift an equal-mass binary of the stated total mass would produce at the measured period and redshift; the constraint becomes binding once $\Delta\varepsilon$ falls below it. Column 2 is the precision achieved over 18.1\,yr. $T_{\rm req}$ is the baseline needed for the $M_{\rm tot}=3\times10^{9}\,M_\odot$ case, assuming $\Delta\varepsilon\propto T_{\rm obs}^{-3/2}$. $^{\ast}$,$^{\ddagger}$ As in Table~\ref{tab:gw_constraints}.}
\label{tab:forecast}
\footnotesize
\setlength{\tabcolsep}{3pt}
\begin{tabular}{lccccc}
\hline\hline
Association & $\Delta\varepsilon$ & \multicolumn{3}{c}{$|\varepsilon|$ [yr$^{-1}$] for $M_{\rm tot}=$} & $T_{\rm req}$ \\
 & [yr$^{-1}$] & $10^{9}M_\odot$ & $3\times10^{9}M_\odot$ & $10^{10}M_\odot$ & [yr] \\
\hline
PG 1553+113 & $0.0021$ & $7.3\times10^{-5}$ & $4.5\times10^{-4}$ & $3.4\times10^{-3}$ & $50$ \\
B2 1215+30 & $0.0028$ & $2.1\times10^{-5}$ & $1.3\times10^{-4}$ & $9.8\times10^{-4}$ & $140$  \\
S4 1144+40$^{\ast}$ & $0.0014$ & $4.3\times10^{-5}$ & $2.7\times10^{-4}$ & $2.0\times10^{-3}$ & $54$ \\
S5 1044+71$^{\ast}$ & $0.0010$ & $5.0\times10^{-5}$ & $3.1\times10^{-4}$ & $2.3\times10^{-3}$ & $39$ \\
TXS 1902+556$^{\ast}$ & $0.0062$ & $3.6\times10^{-5}$ & $2.2\times10^{-4}$ & $1.7\times10^{-3}$ & $170$  \\
ZS 0214+083$^{\ast}$ & $0.0058$ & $1.1\times10^{-5}$ & $7.1\times10^{-5}$ & $5.3\times10^{-4}$ & $340$ \\
PKS 0426$-$380$^{\ast}$ & $0.0014$ & $3.4\times10^{-5}$ & $2.1\times10^{-4}$ & $1.6\times10^{-3}$ & $64$ \\
PKS 0454$-$234$^{\ast}$ & $0.0009$ & $3.4\times10^{-5}$ & $2.1\times10^{-4}$ & $1.6\times10^{-3}$ & $48$ \\
\hline
Mkn 501$^{\ddagger}$ & $0.0043$ & $7.6\times10^{-6}$ & $4.7\times10^{-5}$ & $3.5\times10^{-4}$ & $370$  \\
\hline
\end{tabular}
\end{table}

%% file: table_bg_final.tex
\begin{table}[!h]
\centering
\caption{95\% upper limits on the binary fraction $f_b$ of systems like the anchor source from the NANOGrav 15\,yr free spectrum (Hellings--Downs), for parent-population factors $2\Gamma^{2}=1$, $50$ and $200$. Unless stated, the population has a constant comoving density to $z=1$. $^{a}$Uniform density within 1\,Gpc. ``Bins'' gives the frequencies used and ``Mass'' the parent mass relative to that of the anchor. Dots: no constraint ($f_b>1$). At the one-sided 95\% lower bound of a density inferred from one object every limit is $19.5$ times larger.}
\label{tab:bg}
\footnotesize
\setlength{\tabcolsep}{3pt}
\begin{tabular}{lllccc}
\hline\hline
 Anchor & Bins & Mass & \multicolumn{3}{c}{$2\Gamma^{2}$} \\
\cline{4-6}
 & & & $1$ & $50$ & $200$  \\
\hline
 Mkn~501 & all & $M$ & $0.011$ & $2.1\times10^{-4}$ & $5.3\times10^{-5}$  \\
 Mkn~501 & all & $M/3$ & $0.41$ & $8.2\times10^{-3}$ & $2.1\times10^{-3}$  \\
 Mkn~501 & $\geq15.8$\,nHz & $M$ & $0.13$ & $2.5\times10^{-3}$ & $6.3\times10^{-4}$  \\
 Mkn~501 & $\geq15.8$\,nHz & $M/3$ & \dots & $0.099$ & $0.025$  \\
 Mkn~421 & all & $M$ & $9.2\times10^{-3}$ & $1.8\times10^{-4}$ & $4.6\times10^{-5}$  \\
 Mkn~501$^{a}$ & all & $M$ & $0.022$ & $4.5\times10^{-4}$ & $1.1\times10^{-4}$  \\
\hline
\end{tabular}
\end{table}